%% file: 000-asiaccs.tex
\PassOptionsToPackage{table}{xcolor}
\documentclass[sigconf,letterpaper]{acmart}

\input{src/000-my_packages}

\usepackage[T1]{fontenc}
\usepackage{graphicx}
\usepackage{amsmath}
\usepackage{booktabs}
\usepackage{tabularx}
\usepackage{multirow}
\usepackage{enumitem}
\usepackage{subcaption}
\usepackage{float}
\usepackage{tikz}
\usepackage{pifont}
\usepackage{url}

\usetikzlibrary{arrows.meta,positioning,fit,calc}
\AtBeginDocument{%
  }

\setcopyright{acmlicensed}
\copyrightyear{2026}
\acmYear{2026}
\acmDOI{XXXXXXX.XXXXXXX}
\acmConference[ASIACCS '27]{ACM Asia Conference on Computer and Communications Security}{July 12--16, 2027}{Macau, China}

\begin{document}

\title{\name: A family-centric multi-role active probing approach for IoT C2 server detection}

\author{S M Maksudul Alam}
\email{salam031@ucr.edu}
\affiliation{%
  \institution{University of California, Riverside}
  \city{Riverside}
  \state{CA}
  \country{USA}
}  

\author{Mohammad Jaminur Islam}
\email{misla056@ucr.edu}
\affiliation{%
  \institution{University of California, Riverside}
  \city{Riverside}
  \state{CA}
  \country{USA}
}  

\author{Zhaowei Tan}
\email{ztan@ucr.edu}
\affiliation{%
  \institution{University of California, Riverside}
  \city{Riverside}
  \state{CA}
  \country{USA}
}

\author{Srikanth V. Krishnamurthy}
\email{krish@cs.ucr.edu}
\affiliation{%
  \institution{University of California, Riverside}
  \city{Riverside}
  \state{CA}
  \country{USA}
}

\author{Michalis Faloutsos}
\email{michalis@cs.ucr.edu}
\affiliation{%
  \institution{University of California, Riverside}
  \city{Riverside}
  \state{CA}
  \country{USA}
} 

\begin{abstract}
    \input{src/000-abstract}

\end{abstract}



\maketitle

\section{Introduction}
\label{sec:intro}
\input{src/010-introduction}
\section{Background}
\label{sec:background}

\input{src/020-background_problem}

\vspace{-5pt}
\section{Overview of Our Work}
\label{sec:overview}
\input{src/030-overview}

\section{\name: Design Detail}
\label{sec:method}
\input{src/040-methodology}

\input{src/041-source_code}

\input{src/042-automated_profiling}

\input{src/043-detection_techniques}

\input{src/044-family_specific_uber_approach}

\section{Tuning Our Approach}
\label{sec:construction}
\input{src/050-data_analysis_construct_multiprobe}

\section{Evaluating Our Approach}
\label{sec:Eval_of_ubers}

\input{src/060-evaluation}

\section{Case Study: C2 Server Detection in the Wild}
\label{sec:case-study}
\input{src/070-case_study}

\vspace{-5pt}
\section{Related Work}
\label{sec:related-work}
\input{src/080-related_work}

\vspace{-5pt}
\section{Discussion}
\label{sec:discussion}
\input{src/090-discussion}

\vspace{-5pt}
\section{Limitation and Future Work}
\label{sec:limitation}
\input{src/091-limitation_and_future_work}

\vspace{-5pt}
\section{Conclusion}
\label{sec:conclusions}
\input{src/100-conclusion}

\bibliographystyle{ACM-Reference-Format}
\bibliography{AsiaCCS27_MultiProbe}

\appendix
\input{src/110-appendix}

\end{document}

%% file: src/000-my_packages.tex
\usepackage[colorinlistoftodos]{todonotes} 
\usepackage{algorithmic}
\usepackage{algorithm}
\usepackage{xspace}

\usepackage{wrapfig}

\usepackage{graphicx}
\usepackage{subcaption}
\usepackage[export]{adjustbox}

\usepackage{colortbl}

\usepackage{fontawesome5}  

\definecolor{carnationpink}{rgb}{1.0, 0.65, 0.79}
\definecolor{cinnabar}{rgb}{0.89, 0.26, 0.2}
\definecolor{darkviolet}{rgb}{0.58, 0.0, 0.83}

\newcommand{\role}{role\xspace} 
\newcommand{\Role}{Role\xspace} 
\newcommand{\roles}{roles\xspace}

\newcommand{\repo}{codebase\xspace} 
 
\newcommand{\repos}{codebases\xspace}

\newcommand{\allbin}{10,190\xspace} 
\newcommand{\trainbin}{7,310\xspace} 
\newcommand{\testbin}{2,880\xspace}

\newcommand{\signatures}{signatures\xspace}

\newcommand{\uber}{multiProbe\xspace} 
\newcommand{\Uber}{MultiProbe\xspace}

\newcommand{\name}{MultiProbe\xspace}

\newcommand{\playbook}{playbook\xspace} 
 
\newcommand{\host}{host\xspace}

\newcommand{\hosts}{hosts\xspace}

\usepackage{threeparttable}

\newcommand{\module}{module\xspace} 
\newcommand{\Module}{Module\xspace} 
\newcommand{\modules}{modules\xspace} 
 
\newcommand{\moduleA}{A\xspace} 
\newcommand{\moduleB}{B\xspace}
\newcommand{\moduleC}{C\xspace}
\newcommand{\moduleD}{D\xspace}

\newcommand{\tifs}{threat intelligence feeds\xspace}

\definecolor{dkgreen}{rgb}{0,0.6,0}
\definecolor{gray}{rgb}{0.5,0.5,0.5}
\definecolor{mauve}{rgb}{0.58,0,0.82}

\renewcommand\_{\textunderscore\allowbreak}
\newcommand{\vnote}[1]{{\color{blue}[Vivek: \color{red}{\textbf{#1}}]}}

\newcommand{\krish}[1]{ {\textcolor{red}{[SK:}} \textcolor{teal}{#1]} }

\newcommand{\miii}[1]{{{\textcolor{red}{[MF:} \textcolor{purple}{#1]}}}}
\newcommand{\miok}[1]{ {\textcolor{blue}{MF:}} {\textcolor{dkgreen}{#1}}}

\newcommand{\zt}[1]{{\textcolor{red}{[ZT:} \textcolor{teal}{#1]}}}  
\newcommand{\ztok}[1]{{\textcolor{blue}{[ZT:} \textcolor{brown}{#1]}}}  

\newcommand{\mim}[1]{{\textcolor{red}{[Mim:} \textcolor{blue}{#1]}}}  

\newcommand{\mimok}[1]{{\textcolor{red}{[Mim:} \textcolor{mauve}{#1]}}}  

\newcommand{\jami}[1]{{\textcolor{purple}{[Jami:} \textcolor{orange}{#1]}}} 

\newcommand{\vj}[1]{{\textcolor{red}{[VJ:} \textcolor{blue}{#1]}}}

\newcommand{\revupdates}[1]{{\color{blue} #1}}

\newcommand{\eatreminders}[1]{
   \renewcommand{\zt}[1]{}
   \renewcommand{\ztok}[1]{##1}
   \renewcommand{\miii}[1]{}
   \renewcommand{\miok}[1]{##1}
   \renewcommand{\mim}[1]{}
   \renewcommand{\mimok}[1]{##1}
   \renewcommand{\krish}[1]{}
   \renewcommand{\vnote}[1]{}
   \renewcommand{\revupdates}[1]{##1}
   \renewcommand{\vj}[1]{##1}
   \renewcommand{\jami}[1]{}
}

 \eatreminders

\newcounter{takeaway}

\definecolor{LightCyan}{rgb}{0.88,1,1}

\usepackage[most]{tcolorbox}

\usepackage{pdfrender}

\definecolor{ForestGreen}{rgb}{0.13, 0.55, 0.13}

%% file: src/000-abstract.tex
C2 servers are the operational core of botnets, and detecting them is critical in safeguarding the IoT ecosystem, where resource limitations preclude robust defenses. 
The challenge is that botnet families exhibit wildly variable behaviors, and {\em one size does not fit all}.
As a result,  many families cannot be detected effectively by existing probing approaches, which rely solely on the communication between a C2 server and its bot (bot-to-C2 communication).
Our key insight is that C2 servers exhibit other {\em operational roles and functions}, such as 
serving their administrators.
Operationalizing this insight, we develop \name, an active probing approach 
that can detect C2 servers of a plurality of malware families effectively.
Our key innovations are threefold.
First, we introduce four novel C2 probing techniques that
leverage four distinct {\em operational roles}, going beyond the widely-used bot-to-C2 communication
function.
Second, we develop a systematic method to combine our detection techniques to create a family-optimized \name approach.
Third, we develop an end-to-end automated pipeline that collects malware binaries and extracts their probing information, which provides a continuous collection and finetuning capability for informing any active probing approach.
We collect and use \allbin recently-reported IoT malware binaries across eight families, with 1,202 distinct C2 servers, and 10,500 benign servers.
Our \name approach outperforms baseline methods substantially in our evaluation.
First,  our approach can identify at least 90\% of the C2 servers of two families 
that prior methods miss completely (Hajime and Mozi) in our evaluation dataset.
Second, our approach detects C2 servers with  88\% recall (with 98\% precision) 
compared to 31\% recall of the closest baseline.
Finally, we deploy \name in a case study on 4.2M IP:port pairs, and we detect 1,067 live C2 servers, including 175 not reported in popular \tifs.

%% file: src/010-introduction.tex
Detecting botnet Command-and-control (C2) servers provides a high-impact pathway for mitigating botnet-driven cybercrimes such as distributed denial-of-service (DDoS) attacks, cryptocurrency mining, ransomware campaigns, etc.~\cite{bitdefender_c2, secuinfra_cc}. These malicious servers form the operational backbone of botnet infrastructures, and disrupting their coordination results in taking down the
botnet activities~\cite{spamhaus_blacklist, c2_taken_down, shadowserver}. The trend and the impact of C2-driven operations have escalated at an alarming rate, 26\% increase according to the Spamhaus report, in recent years~\cite{spamhaus_report_2025}. In September 2025, Cloudflare mitigated a DDoS attack peaking at 22.2~Tbps and 10.6~billion packets per second \cite{cloudflare_ddos_222tbps_2025, cloudflare_x_2025}. Similarly, in October 2025, Microsoft Azure blocked a 15.72~Tbps multivector attack attributed to the Aisuru (Mirai-variant) botnet involving over 500K compromised devices \cite{azure_ddos_2025}.

The need to detect C2 servers is more pressing in the IoT botnet ecosystem~\cite{iot_abundance}.
First, IoT devices often have limited resources and cannot support sophisticated protection systems, so they are more likely to be compromised and turned into bots. 
Second, the scale of the IoT ecosystem is rapidly increasing globally, with an estimated 21.1 billion connected IoT devices today and more than 50 billion expected by 2035~\cite{iotanalytics2024}. At the same time, the number of vulnerable IoT devices increases by 136\% year over year~\cite{forescout_riskiest_devices_2024}. These conditions make large-scale compromise and attack campaigns increasingly affordable for adversaries~\cite{iot_trivialcompromise,iot_weaksecurity}. Consequently, proactive C2 detection through active probing is essential for identifying and disrupting IoT botnets before they cause damage.


\begin{figure*}[t]
  \centering
  \includegraphics[width=0.75\textwidth]{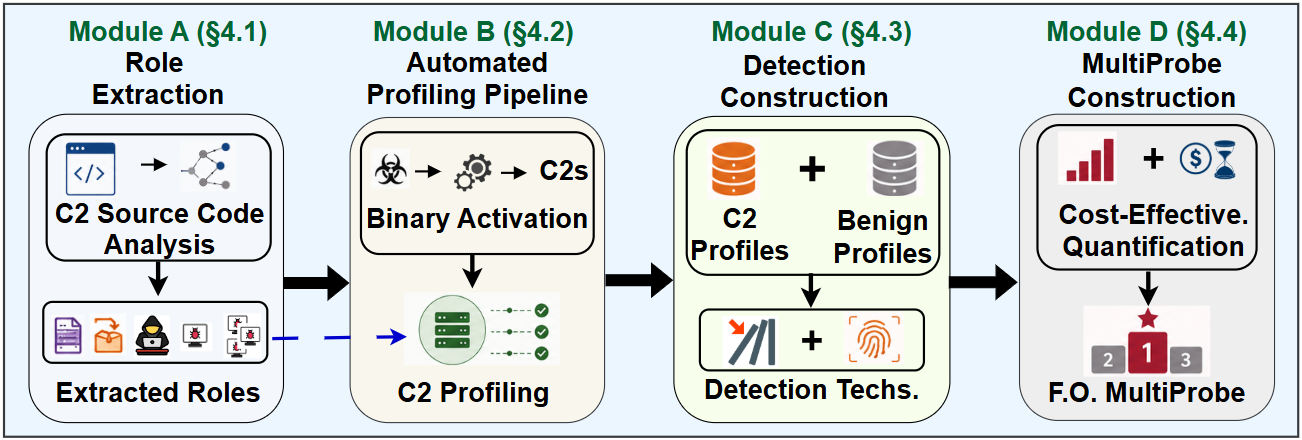}
  \caption{The four \modules of our approach: (A) source-code-inspired identification of C2 server roles, (B) our automated malware binary profiling pipeline, (C) our novel role-centric detection techniques, (D) our \uber detection approach.}
  \label{fig:overview}
\end{figure*}

\textbf{Problem Definition.}
Our overarching goal is to determine whether a given IP:port pair\footnote{
We discuss the issue of selecting the IP address and port numbers in \S\ref{sec:discussion}, which is a complementary part of the broader problem. 
   \miok{This capability could even be useful to verify liveliness of an  IP or IP:port target that a
threat intelligence service reports. 
    }
}
is operating as a C2 server of a given IoT malware family. 
This is an essential capability for an active probing capability.
Clearly, we want to achieve this in the most cost effective way possible, if we want to enable large scale probing explorations. 
Providing this capability requires addressing these key challenges:
(\textbf{C.1}) the detection mechanism must remain effective even when a target C2 server "refuses" to engage over its bot-to-C2 communication channel~\cite{MalNet-Davanian22, C2Store-Vivek-2023, C2Miner-Davanian-2024};
(\textbf{C.2}) it has to detect C2 servers across heterogeneous malware families, as ``one size does not fit all'';  (\textbf{C.3}) the approach should be robust to their evolving protocols and behaviors~\cite{RecordedFuture-Predict2025-Takeaways, MAHBOUBI2025101728, bailey2009survey, asadi2024botnets}; and (\textbf{C.4}) the detection process must be resource-efficient, in terms of computational resources and the number of probe packets per target to enable Internet-scale probing.


\textbf{The state of the art.}
To the best of our knowledge and despite notable progress, existing C2-discovery approaches rely exclusively on the {\em bot-to-C2 communication}, 
namely attempting to join a C2 server as a bot.
Prior approaches can be broadly categorized into three groups.
First, the most prominent category relies on activating the malware binary and using the generated traffic to probe C2 servers~\cite{MalNet-Davanian22, C2Miner-Davanian-2024}.
Second, a few efforts replay the packets from captured bot-to-C2 communication traces to elicit incriminating responses from  the target server~\cite{nappa2014cyberprobe, gu2009active}.
Third, several efforts use dynamic analysis and reverse engineering of malware binaries to emulate bot-to-C2 protocols~\cite{xu2014autoprobe, herwig2019measurement, bock2023end, stevens2024blueprint}.
 None of these works satisfy all the challenges in our problem definition above.
   First, they all require an active C2-bot communication channel, which has been reported to be "flaky" and inconsistent~\cite{MalNet-Davanian22, C2Store-Vivek-2023, C2Miner-Davanian-2024}.
  In addition, many of these methods exhibit additional constraints: (a) they are computationally expensive~\cite{MalNet-Davanian22, C2Miner-Davanian-2024}, or (b) they rely on knowing the bot-to-C2 communication protocol for the malware family of interest, and have been shown to not adapt to variations and changes~\cite{bock2023end, famera2025analyzing, stevens2024blueprint}.
We elaborate on prior work and their differences to our approach in \S\ref{sec:related-work}.

\mim{justify somewhere, if multiple tech is applied on any family, it can detect the server even if one technique fails. we can identify the C2 server that other traditional techniques miss.}

\textbf{Contribution.}
We develop \name, an active probing approach 
that can detect C2 servers of a plurality of malware families effectively and at scale.
Our key insight is that a C2 server exhibits several operational roles beyond  accepting new bot registrations. Specifically, a C2 server: enables administrator login, provides file hosting, and engages in malware proliferation. We see this as a missed opportunity: we identify and operationalize these roles for detecting C2 servers more effectively.
Our key innovations are threefold. 
First, we introduce four novel techniques that
leverage four distinct {\em operational roles} in identifying a C2 server, going beyond the commonly-used bot-to-C2 communication role (resolving challenge C.1). 
Second, we develop a systematic method to combine our detection techniques to create a family-optimized \uber approach (overcoming challenge C.2).
Third, we develop an automated pipeline that collects recently reported malware binaries and extracts their probing information. This pipeline provides continuous and up-to-date information for guiding any active probing approach (addressing challenge C.3). 
Finally, our approach overcomes the resource-efficiency challenge (C.4) by not activating malware binaries each time we probe.
A visual overview of our approach is depicted in Fig.~\ref{fig:overview}.


We substantiate and evaluate our approach using \allbin recent IoT malware  binaries captured by our pipeline,
which consists of two independently collected subsets.
First, we inform our techniques using a subset of \trainbin  binaries, 
659 C2 servers, and 8,000 benign servers collected over five months.
We then validate our approach on a disjoint dataset of \testbin binaries, 543 C2 servers, and 2,500 benign servers independently collected. Finally, we conduct a real-world case study using 4.2M IP:port pairs. Our key findings are summarized below.



\textbf{a. Our four new techniques increase identification
success substantially. }
We show that our techniques are complementary and detect C2 servers that are often missed by the prior approaches.
The difference can be attributed to the case where: (a) a C2 server does not engage in a bot-to-C2 communication, or (b) we do not have the right binary or C2 communication trace to actively probe with.
This is when the role-based methods add value.
For example, for Hajime and Mozi, our approaches detect 90\% and 92\% of the C2 servers, respectively, while baseline methods fail to detect any server of these families in our dataset.

\textbf{b. Our  \name approach significantly outperforms the baseline approaches.} Our approach combines the powerful new techniques and their ability to perform well for different families. As a result, our approach has an 88\% recall compared to 31\% for the binary activation baseline, a substantial difference. Both approaches exhibit high precision: 98\% and 100\%, respectively. Furthermore, the replay-based baseline performs much worse with 28\% recall and 93\% precision.

{\bf c. A large-scale case study.} We deploy our approach over our target space of 4.2M IP:port pairs, which correspond to 877-- /24 subnets that exhibited malware activity per URLHaus~\cite{URLhaus}, as we explain later.
We identify 1,067 live C2 servers across five families, among  which 175 servers had not been identified by \tifs.

{\em Open access and sharing.} We intend to share our artifacts with the research community including: (a) our malware binaries, (b) profiles of the malware binaries w.r.t. the techniques that apply to them and the packets that can trigger responses,   (c) packet traces from our engagement with C2 servers, and (d) lists of benign and malicious servers.

%% file: src/020-background_problem.tex
We present  background context and describe key challenges.



\noindent
{\bf Malware binary and family, Bot and C2 server:} 
A \textit{malware binary} is an executable that infects a device and performs malicious activities. The malware binaries are usually organized into \textit{families} according to shared behavior, communication patterns, and propagation mechanisms. A \textit{bot} is a compromised device that has been infected by malware and forms a \textit{botnet}, joining other bots to fulfill a common goal.

 A \textit{C2 server} is a more privileged node that both accepts new bots and coordinates botnet activity by commanding and controlling the bots. In hierarchical botnets, the recognition of C2 server is straightforward. 
Recently, the term C2 server has expanded to include both hierarchical and peer-to-peer botnets and it refers to devices that can act as ``communication gateways'' to the botnet~\cite{nappa2014cyberprobe,xu2014autoprobe}.
Here, we use C2 server in a broader sense to also cover nodes in peer-to-peer botnets.

\noindent\textbf{The life of an IoT bot.}
As we mention in the introduction, IoT botnets have emerged as an attractive attack vector: there are billions of IoT devices with
limited defensive capabilities, which makes them easy to compromise. IoT botnets expand by scanning the Internet. 
In the proliferation stage, a bot compromises other devices by finding open Telnet or SSH ports and tries default or weak passwords, or exploits a known device flaw \cite{antonakakis2017understanding, papa2015iotpot}.
If the bot compromises the new device, it reports it to a loader, which installs a binary built for that device's architecture~\cite{alrawi2021circle, antonakakis2017understanding}, and device turns into a new bot. The new bot then registers with its C2 server and waits for commands, such as starting a DDoS attack. Many IoT binaries live only in the RAM memory, so a reboot clears the device, and the botnet must keep re-infecting to keep its size \cite{alrawi2021circle}.
Resource limitations of IoT devices often make the bot-to-C2 protocol unencrypted, unlike PC malware
secure it utilizing
TLS or generated domains~\cite{alam2026botscan}. Additionally, IoT C2 servers are cheap and disposable: operators rotate them quickly, and a live server does not always answer its bots \cite{C2Miner-Davanian-2024, alam2026botscan, tanabe2020disposable}. The malware family also decides whether a fixed address exists at all. Mirai and Gafgyt bots carry their C2 address in the binary, while Mozi and Hajime find peers at runtime, so no address can be read out \cite{Netlab360-Mozi-DHT-2019, herwig2019measurement}.

\noindent\textbf{Detecting C2 servers by active probing.} Active probing engages a candidate server directly. It sends the target a payload that a C2 server of the family in question would accept and reply to, and decides from that reply whether the target is a live C2 server \cite{gu2009active, alam2026botscan, C2Miner-Davanian-2024, nappa2014cyberprobe}. Three factors can limit this approach: (a) the server must be responsive, (b) the probing payload must elicit a response from the server, and (c) the interpretability of exchanged interactions. We review the active probing methods for C2 server detection in \S\ref{sec:related-work}.

%% file: src/030-overview.tex
\label{subsec:approach-overview}




We briefly revisit the problem formulation and present an overview of our approach, which we discuss further in the next section.

{\bf Part 1. Problem formulation.}
We elaborate on the problem that we discussed in the introduction: given a candidate IP:port pair, we want to determine whether it operates as a C2 server of a given IoT malware family. A solution must handle the four challenges mentioned earlier: (C.1) servers that do not respond to their bots, (C.2) protocols that differ across families, (C.3) protocols that change over time, and (C.4) candidate spaces large enough to demand efficient probing. The solution should also operate under black-box constraints, namely, with no privileged access to the target host or its network.

We can broaden and formalize the problem as follows.
Given an IP address space $\mathcal{I} = \{i_1, i_2, \ldots, i_n\}$, port-set $\mathcal{P} = \{p_1, p_2, \ldots, p_n\}$, and a target malware family $F$, determine whether each IP $i \in \mathcal{I}$ on port  $p \in \mathcal{P}$ operates a IoT C2 server of family $F$. The input of the problem consists of an IP addresses set $\mathcal{I}$, a port set $\mathcal{P}$, and a family $F$. The output is a binary classification $C: \mathcal{I} \times \mathcal{P} \rightarrow \{0, 1\}$, where $C(i, p) = 1$ indicates $i:p$ 
operates a C2 of $F$.  

{\noindent \bf Assumptions and scope.} Note that we also consider P2P botnet peers as C2 servers, as they often disseminate configuration updates and propagate attack commands among other botnet members.

We exclude per-family protocol reverse engineering: recovering an encrypted or custom bot-to-C2 protocol requires binary analysis per family and variant, which repeats at every protocol change~\cite{bock2023end, herwig2019measurement}. We instead use externally observable behavior and replay of captured bot traffic, neither of which requires reverse engineering. \S\ref{sec:Eval_of_ubers} shows that MultiProbe still
detects families where bot-to-C2 probing is limited.

{\bf Part 2. Design Overview.}

Our solution rests on a key observation: 
 a C2 server exhibits several operational roles beyond  accepting new bot registrations, as we discussed earlier.
We exploit these additional, complementary roles to develop detection methods. We infer them by analyzing public C2 source code.
We then develop an automated pipeline that takes as input a malware binary and identifies what role-based techniques can be effective in detecting its associated C2 server. In more detail, we activate the malware binary, identify its communication with its C2 server (if such communication is attempted),  and then we probe and profile the C2 server.  We derive role-specific detection techniques, which could help us detect C2 servers of that malware family. Finally, we develop a systematic method to combine these techniques (using our cost-effectiveness metric into a family-optimized \name approach (\S\ref{method:mod-D}). We briefly introduce our four interrelated modules representing the workflow.

\textbf{\Module \moduleA: Source-code-inspired \role extraction.}
We develop a semi-automated approach to analyze the source-code of C2 servers, which are publicly available~\cite{Rokon-SourceFinder2020}, in order to investigate their different functions. This leads us to identify four new \roles that we exploit in C2 server detection.


{\bf The four new and one traditional \roles used in detection.} We synthesize the source-code analysis results into the following operational \roles, each corresponding to a distinct service that a C2 server provides. The first four of these \roles have not been operationalized in C2 server detection, although a few of them have been observed individually before. For each \role, we profile the role-specific interactions observed from live C2 servers and derive a probe that elicits distinctive C2 responses for detection.

{\em \Role 1:} {\bf Admin login.} Some C2 servers expose an admin-level login service for the botnet manager. When an appropriate probe exercises this service, the server returns protocol-specific responses containing distinctive login prompts and terminal commands, which are characteristic of the C2 family. The responses provide a positive signal for C2 identification.


 

{\em \Role 2:} {\bf Suspicious file hosting.} C2 servers often host files for distribution and botnet maintenance, such as malware binaries, shell scripts, and configuration files. These files are observable by Nmap scanning~\cite{nmap2026}. The presence of such files, and in particular patterns of filenames or content matches, can be used as detection artifacts for known C2 families.



{\em \Role 3:} {\bf Proliferation.} Some C2 servers attempt to infect any device that comes into contact by sending it a malware executable, on request or unsolicited. The telltale sign is the response content and the responding behavior that contrast with the commonly used bot-to-C2 communication packets.


{\em \Role 4:} {\bf IP deduplication.} 
Some C2 servers 
enforce the following rule: the bots that report to them should have distinct IP addresses. As a result, they reject enlisting a new bot, if they already have a bot with that IP address. This rejection often takes place during the establishment of the TCP handshake, and some servers send an explicit "termination" message to end the connection.
This is important since establishing a TCP connection is agnostic to the specifics of the bot-to-C2 communication protocol.



{\em \Role 5:} {\bf Bot-to-C2 communication.} This is the role that the vast majority of previous work has used exclusively. The C2 server recruits a new device as its bot and communicates.

{\bf \Module \moduleB: Automated profiling pipeline.} We engineer a fully-automated pipeline that consists of four steps:
(a) collecting recently-reported malware binaries hourly,
(b) activating them in a sandbox,
(c) identifying their attempt to connect to a C2 server, and if live, logging their communication,
(d) profile the interactions of C2 servers on the \roles mentioned in \Module \moduleA. 
Because the binary feed under-represents some families, we additionally profile C2 servers of those under-represented families obtained from threat intelligence feeds. We also profile verified benign servers, so that \Module \moduleC can generate C2 signatures by contrasting C2 interactions against benign ones (more details in \S\ref{sec:automated-profiling}). The resulting C2 and benign interaction profiles are used in \Module \moduleC.


{\bf \Module \moduleC: \Role-centric detection techniques.}  Based on the logs of C2 interaction profiles (from \Module \moduleB) and these benign ones, we then create a set of detection techniques for each family. The techniques include (a) \textit{triggers}: the payload or packet sequence capable of eliciting a distinctive response from the C2 server for a role, and (b) \textit{C2 signatures}: the related indicators that differentiate a C2 response from a benign one.

{\bf \Module \moduleD: Construction of family-optimized
\name approaches.} For each family, we create a recommended C2 server detection strategy that optimally combines the applicable detection techniques. In fact, we develop a data-driven approach that prioritizes the techniques with their {\em effectiveness score} which we introduce. 

\begin{table}[t]
\caption{Our datasets and their related sections.}
\vspace{-5pt}
\label{tab:datasets}
\centering
\setlength{\tabcolsep}{4pt}
\renewcommand{\arraystretch}{1.2}
\begin{tabularx}{\columnwidth}{|l|X|c|}
\hline
\rowcolor[RGB]{90,240,110}
\textbf{Dataset} & \textbf{Description} & \textbf{Section} \\
\hline
\hline
\cellcolor[RGB]{253,219,76} SC-DB & 256 C2 server codebases of Mirai and Gafgyt families, and findings & \cellcolor[RGB]{182,232,205} \S\ref{sec:res_sc_analysis} \\
\hline
\cellcolor[RGB]{253,219,76} Malware-DB & 10,190 malware binaries and their metadata across eight families & \cellcolor[RGB]{182,232,205} \S\ref{sec:automated-profiling-result}, \S\ref{sec:Eval_of_ubers} \\
\hline
\cellcolor[RGB]{253,219,76} Profile-DB & Data of interaction-profiles for 659 C2 servers and 8,000 benign servers & \cellcolor[RGB]{182,232,205} \S\ref{sec:automated-profiling-result} \\
\hline
\cellcolor[RGB]{253,219,76} Signature-DB & 36 C2 triggers requests and 33 C2 signatures across families & \cellcolor[RGB]{182,232,205} \S\ref{sec:detection-technique-result} \\
\hline
\cellcolor[RGB]{253,219,76} Eval-DB & A set of 543 C2 and 2,500 benign servers for validating \name & \cellcolor[RGB]{182,232,205} \S\ref{sec:Eval_of_ubers} \\
\hline
\end{tabularx}
\vspace{-10pt}
\end{table}

\noindent\textbf{Part 3. Datasets.} We create and use several datasets, some of
them through our automated pipeline in Module B. We describe our datasets in
Table~\ref{tab:datasets}. The \textbf{SC-DB} dataset contains 256 C2 server codebases of
two popular IoT malware families, Mirai and Gafgyt, which we analyze to infer the
operational roles and functions of C2 servers. The \textbf{Malware-DB} dataset initially
comprises 7,310 recent IoT malware binaries across eight families, collected from
the feed of MalwareBazaar between \textbf{Sept.\ 2025 and Jan.\ 2026}, together with their
metadata, through our automated pipeline to produce the C2 server profiling data.
The \textbf{Profile-DB dataset} contains the profiling data generated over the same period
from 659 C2 servers and 8,000 benign servers, and we use it to derive C2
signatures to develop our probing techniques. Finally, the \textbf{Eval-DB} dataset,
generated between \textbf{Feb.\ 2026 and Mar.\ 2026}, is used to evaluate our probing
techniques, and it includes 543 C2 servers and 2,500 benign server IPs. To
produce Eval-DB, we collected a further 2,880 malware binaries to find live C2
servers in that period. Notably, \textbf{Profile-DB and Eval-DB are collected
independently over different time periods}: we develop our techniques on the
former and evaluate them on the latter, so no evaluation data informs
development. Only after the evaluation is complete do we append these 2,880
binaries and their metadata to Malware-DB, which serves purely as our cumulative
record of collected samples, bringing its total to 10,190.

We provide additional details when we use the datasets.
\mim{MalwareDB is the collecion of malware only. Yes, date can make evryting clear, i am adding it. MalwareDB is the dataset we create by dumping our malware}

%% file: src/040-methodology.tex

We   describe the four modules of our approach in-depth.

%% file: src/041-source_code.tex
\subsection{Module A: Source-code-inspired roles
} 
\label{subsec:module-a}

The purpose of \Module \moduleA is to infer the operational \roles introduced in \S\ref{sec:overview} by analyzing C2 server source code. Module B then leverages these \roles to profile server interactions. We collect and systematically analyze this source code in three steps, described below. (See Appendix~\ref{app:methodology} for more detail.)




\textbf{a. Source code collection.}
We start by collecting C2 server source-codes. It has been reported that GitHub contains many repositories and archives, e.g.\textit{ R00tS3c/DDOS-RootSec} archive: a public collection of real-world botnet frameworks~\cite{R00tS3c2026ddosrootsec}, with botnet-specific source-code~\cite{Rokon-SourceFinder2020}. Naturally, our approach can work with any source code independently of its provenance.
We use the term {\bf \repo} to refer to a complete source code package, crawled from GitHub repositories. As many repositories are forks or minor variants, we normalize each codebase by concatenating the source files in lexicographic path order and automatically deduplicate on the normalized form, following standard source-code similarity practices~\cite{rokon2021repo2vec, Rokon-SourceFinder2020}; this removes exact and cosmetic duplicates, while substantive edits remain distinct (we discuss this limitation in \S\ref{sec:discussion}). \mim{we may need human intervention if the file-naming convention inside a \repo does not follow the overall trend. we can discuss in \S\ref{sec:discussion}).}


\textbf{b. Targeted source code analysis.} We automatically analyze the source code with a focus on identifying the communication points, e.g., connection sockets: (a) the association of payloads with each communication point, (b) the structure and content of those payloads, and (c) the server operations as per payload processing. To achieve this, we conduct a three-step process:
(a) identify the initialization of the network connection sockets, each of which is a communication point, (b) build a static call graph to identify and extract the subroutines reachable from each connection point, and (c) extract the payload-processing logic and the conditional branches. Finally, this reduces each \repo to a set of socket-relevant \mimok{code snippets}, whose role assignments are established by the follow-up manual verification.

\textbf{c. Observing \roles and behavior implementations.} By manually analyzing the extracted snippets in each \repo, we identify: (a) which role each socket connection serves, and (b) the payload structure and semantics for that role, including operational parameters such as timeouts and the implementation choices that distinguish it from the same role in other variants. These observations provide guidelines for what to look for and how to interpret behaviors observed in the next \modules. \mimok{Finally, we group \repos whose \role workflows are identical and treat each group as one implementation variant. Thus, the number of groups gives the variant counts we report in \S\ref{sec:res_sc_analysis}.}

%% file: src/042-automated_profiling.tex
\vspace{-5pt}
\subsection{\Module \moduleB: Automated profiling pipeline} \label{sec:automated-profiling}


 We engineer a fully automated pipeline for profiling server-interactions on the \roles we identify in \Module \moduleA. We describe the steps of profiling pipeline in detail as follows.

\textbf{a. Collecting binaries.}
Our automated pipeline collects recent IoT malware binaries from MalwareBazaar~\cite{MalwareBazaar} on an hourly basis from \textbf{Sep. 2025 to Jan. 2026}. Because C2 servers are often short-lived, the hourly cadence increases the likelihood that the associated server is still live when a binary is activated \mim{cite}. The collected binaries reflect the naturally occurring distribution across families over time. We use MalwareBazaar's family classification, which identifies only major families and provides no variant-level information.


{\bf b. Activating the binaries.}
To maximize the chances of communicating with its C2 server, we activate each binary immediately after collection. We use the controlled sandboxes to ensure the malware does not escape or infect other devices. Although the collected binaries come with some metadata (family, hash, architecture), we confirm activation-related properties such as architecture and endianness 
using the Linux \textit{file} command, so we can provision the sandbox environment appropriately. We use QEMU-based sandboxes, packaged with a Linux root filesystem, for each supported architecture. We assign each binary to an architecture-compatible sandbox to increase the likelihood of successful activation. Each binary runs for 30 minutes, and all network traffic are captured using TShark~\cite{combs2012tshark}.


\textbf{c. Identifying C2 server IP addresses and related communication packets.} We integrate C2Miner's \textit{Disambiguate-C2-Traffic} algorithm~\cite{C2Miner-Davanian-2024, MalNet-Davanian22} to identify C2 IP:port by analyzing the captured network traffic. The algorithm performs statistical modeling to assign a C2 likelihood score to each IP:port of analyzed traffic based on IP persistence and port exclusivity. \mimok{We describe the algorithm with detail in Appendix ~\ref{app:methodology}, }and the implementation of it is available~\cite{cnchunter_git}. \mimok{The algorithm ranks the IP:ports and picks the top one as the C2 endpoint.} Note that to minimize false positives, we take an additional step: we consider the top five candidates ranked by the algorithm and verify them using reputation services, such as VirusTotal \cite{VirusTotal}. \mimok{This step corroborates correctness in identifying C2 IP:port from the captured traffic}. 
Once we identify the  IP address of the C2 server, we log the packets exchanged with it, for using in the next step.

\textbf{d. Profiling \role-specific interactions of C2 servers.}
We profile how identified C2 servers interact across different \roles. We profile C2 servers in three sequential steps. First, we scan each C2 server IP with Nmap~\cite{nmap2026} to record open ports and running services, including file hosting. Second, we engage the server by active probing. As \Module \moduleA establishes, a C2 server often opens multiple communication endpoints, each serving a specific role; we therefore probe all open ports and observe how the server interacts on each. To corroborate Nmap’s port results, we re-scan open ports with Masscan~\cite{masscan}. For each open port, we establish a TCP connection and then replay the captured bot-side packets. Finally, we record how the server responds to different communication events: an idle client, duplicate connections from the same IP, and a client sending non-bot payloads. Each of the profiling steps is associated with a \role inferred from Module A's source-code analysis. \mimok{Although the \roles are primarily observed in the source code of Mirai and Gafgyt families, this step verifies them empirically with the C2 servers across the concurrent, naturally occurring IoT malware families.} 
We show that the profiling steps can effectively identify distinct C2 responses across IoT families in \S\ref{sec:detection-technique-result}.
We log the scanning reports, probing packets, communication events, and corresponding responses as profile data to develop detection techniques in \Module \moduleC. In addition, we keep track of other probing metrics such as the count of payloads in a trigger, and the CPU and memory usage per probe, which we use in  \Module \moduleD.

{\bf e. Profiling role-specific interactions of additional C2 and benign servers.} Some families are under-represented in the binary feed. In our case, the Mozi, Hajime, and Kaiji families are less present. For this reason, we collect live C2 IPs from other \tifs, such as UrlHaus~\cite{URLhaus} and VirusTotal~\cite{VirusTotal}, which report C2 IP addresses. We then re-run \textit{step d} of \Module \moduleB for the C2 IPs.

To minimize false positives in signature generation, we produce the benign interaction profile so that we can determine the contrasts between C2 and benign responses. We first collect benign server IPs from Censys~\cite{durumeric2015censys} and Shodan~\cite{shodan} platforms over five months as mentioned in \Module \moduleB. The benign IPs are chosen across twelve benign common services such as SSH, Telnet, HTTP, DNS, Honeypots, etc., with at least one candidate of each type. We verify each IP with popular threat feeds and IP reputation platforms like VirusTotal, Talos, and IBM-X-Force~\cite{VirusTotal, talos_reputation, IBMXForce}. Finally, we again re-run \textit{step d} of \Module \moduleB for the benign IPs.


\mim{justify the profiling in d, mention datasets}

%% file: src/043-detection_techniques.tex
\vspace{-5pt}
\subsection{\Module \moduleC: Role-based Detection Techniques}\label{method:mod-C}

We explain how we develop the detection techniques. \mimok{As we mentioned in \S\ref{sec:overview}, each detection technique pairs a trigger with its C2 signature, and we derive one such pair for each combination of family and role, including the traditional bot-to-C2 role.} We split this \module into two parts: C2 signature generation and detection-technique establishment. We describe the parts in detail.

{\bf Part 1. C2 signature generation.} At a high level, C2 signature generation process proceeds by identifying distinctive C2 signatures by analyzing the profiling data. \mimok{The procedure below is the same for every role: what changes across roles is the probe that elicits the response and the content of the resulting signature, not how the signature is derived.}

\textbf{Identifying distinctive C2 \signatures.} 
We process the responses in C2 and benign profiles to identify the indicative parts in them that are distinctive to only C2 servers. We refer to these indicators to \signatures. The identification of C2 signatures follows three steps. First, we extract signature candidates from C2 responses. For plain-text responses, we tokenize on delimiters such as spaces and on variable fields such as numbers and special characters. For binary and partially encrypted responses, we extract the longest substrings that recur across multiple C2 responses. Second, we remove candidate signatures that also appear in benign responses. The remainder form the initial C2 signatures. Third, we refine cases where automated extraction is insufficient. When no pattern survives, or when the entire response is retained as an overly specific signature, we refine manually using communication context such as payload order, frequency, periodicity, and structure, and replace variable fields with regular expressions when they vary across sessions.

\mimok{Part 2 instantiates this procedure for each of the five roles, whose triggers and resulting signatures differ substantially.}

{\bf Part 2. Establishing the detection techniques.} 
As we mentioned earlier, we pair up the \textit{triggers} and corresponding \textit{C2 signatures} to establish detection techniques. A technique is often family-specific and holds one or multiple such pairs as C2 protocols evolve. We describe the \textit{triggers} and \textit{C2 signatures} associated with the roles.



\textbf{T1. Exploiting the admin login \role.}
The triggers that elicit an admin-connection response vary among C2 families. For example, some Mirai variants, that use same port for both bot and C2 admin connections, reveal the C2 admin-connection response on receiving an invalid bot registration request. Others use a dedicated port for admin connections. Web-based C2 servers often show their login banners on a valid HTTP GET request. Wherever possible, we capture the trigger for a family and use it during our active probing.

Determining a C2-admin login signature is challenging. The responses often include terminal-specific commands and static Telnet negotiation sequences, family-specific taglines, etc., that are rarely found in benign responses. As a result, a potential C2 server of a family can be detected by considering whether: (a) it responds to triggers relevant to an admin connection, (b) it responds with a non-error packet, and (c)  the packet contains incriminating "elements" as above. 

\textbf{T2. Exploiting the suspicious file hosting \role.} Many IoT C2 servers host malware binaries and shell scripts for botnet expansion: 95\% of the Mirai codebases we analyze bundle this file serving with the C2 server itself (Appendix~\ref{sec:res_sc_analysis_appendix}). We discover such listings with Nmap HTTP enumeration and FTP anonymous-login probes \cite{nmap2026}.

The C2 signature is the layout of the hosted files, not an ELF binary or an architecture name on its own. Mirrors place architecture information in the path (e.g., \texttt{/packages/mips\_24kc/}) or in structured package names (e.g., \texttt{busybox\_1.36.1-1\_armhf.deb}). We instead require several files with the same name but different architecture extensions (\texttt{*.arm}, \texttt{*.mips}, \texttt{*.mpsl}), flat in one open-directory listing, alongside a shell script (e.g., \texttt{bin.sh}), with sizes in the tens to low hundreds of kilobytes, well below firmware images. For retrieved files, we confirm ELF magic for the claimed architecture, with \texttt{UPX!} as an additional marker. We can use Nmap~\cite{nmap2026} for scanning for listing the open directories, although other tools could also be considered

\textbf{T3. Exploiting the proliferation \role.} We detect a C2 server's attempt to infect the communicating device by distributing malware binaries. T.2 and T3 are distinct techniques: T2 inspects hosted file listings, while T3 observes response behavior, and one does not automatically guarantee the other. \jami{I think this incites reviewer concern about why suddenly we are trying to differentiate between T2 and T.3 if they are actually different; we explain each section independently. Basically, we are inviting reviewers to think that there's some relation between T.2 and T.3} \mim{i agree with you. at the same time i was thinking that if we do not clarify, a reviewer can assume T2 and T3 are the same: if a binary is hosted, it will definitely be spread, so they are not different.}\jami{Then we should say it gracefully... Maybe say that an important point here is that T.3 and T.2 resemble each other, but they are inherently different in purpose or something else... In the current form, we are just treating T2 and T3 differently all of a sudden } We have observed a wide variety of cases in which the server pushes a binary as a response: 
(a) right after the TCP handshake, 
(b) upon receiving any payload post-handshake, 
and (c) upon receiving a specific payload. Hajime follows the first, most aggressive approach, whereas Mirai and Gafgyt often behave as in the last case. The size and abruptness of these responses are already suspicious. In addition, we confirm detection by identifying ELF magic bytes and special tags such as UPX! in the response.

\textbf{T4. Exploiting the IP deduplication \role.} 
We find that some C2 servers can refuse to establish several TCP connections from the same IP address. Once the server accepts the first TCP connection, we check how it handles subsequent ones. First, some C2 servers will send an explicit termination message ("BOTKILL"), which lends itself to reliable detection.
We found several variants of Gafgyt behaving this way.
Second, some other C2 servers will ignore or silent-drop the connection, which makes the detection more challenging. In the future, we intend to experiment with more extensive probing from multiple IP addresses and with a higher number of connections to see if we can detect silent dropping.




\textbf{T5. Exploiting the bot-to-C2 registration \role.}
We revisit the packet replay from the captured C2 communication, which has been used almost exclusively by previous methods.
However, we introduce some nontrivial refinements, which provide a material improvement in performance. We include bot-to-C2 exchanges across interaction gaps from packet loss or silence, capturing the follow-up bot–server exchanges as signatures. In addition, we include the packet exchange context such as payload order, frequency, and periodicity in our signatures to reduce false-positive detection as we mentioned earlier. Finally, we compile the packet replay into a structured framework that we call a \textbf{replay playbook}.


\textbf{The replay playbook structure and information.}
A playbook describes a set of \emph{interaction rules}, extracted from packets exchanged from C2 communication. Our playbook has three major components: 


\begin{enumerate}[leftmargin=*,noitemsep,topsep=2pt]
    \item \textbf{Bot-side request packet sequences}:  The packet sequences generated by the bots represent a new bot registration request and elicit follow-up C2 responses.
    
    \item \textbf{Response packet and signature}: The expected C2 server response packet to the request, and telltale structure or strings that lead to positive identification.
    
    \item \textbf{Interaction map for multi-stepping:}  We map the packet or packet sequences exchanged in a C2 communication, going beyond the bot registration phase. This helps in detection that requires multi-step packet exchanges and establishes engagement to track the server. 
\end{enumerate}

{\bf Improving prior replay methods.} We find two challenges in IoT C2 signature generation that the prior approaches leave unresolved: (a) the beacons, often brief and generic payloads, are discarded because they seem to also appear in benign responses, (b) benign servers such as echo servers can reflect the very payloads used as C2 triggers that are also a part of C2 signatures. 

Our \playbook mitigates the limitations by incorporating the context of packet exchange in C2 communication as described above. Thus, our T.5 outperforms the prior playbook approach, as we show in \S\ref{sec:Eval_of_ubers}.

%% file: src/044-family_specific_uber_approach.tex
\subsection{\Module \moduleD: Construction of family-optimized
\name approaches}\label{method:mod-D}


We develop a systematic approach to combine our detection techniques into a \name approach for each family. When multiple techniques are applied to a family, we order them by empirically measured cost-effectiveness (defined in the following step b) to ensure optimal detection. At a high level, our approach consists of three steps: (a) measure the success and cost of each of the five techniques for the family over the corpus generated in \Module \moduleB, (b) calculate a cost-effectiveness score for each technique, and (c) prioritize the techniques in decreasing order of cost-effectiveness.


{\bf a. Experimentally derived metrics.}
We construct the \name using the development corpus from \Module \moduleB and evaluate it separately on the disjoint Eval-DB in \S\ref{sec:Eval_of_ubers}. For each technique, we re-analyze this development corpus to count 
its hits on signature matching per family, which we use as the technique's success metric. \Module \moduleB also records the following per-probe cost metrics, which we use as the cost term: (a) packets sent, (b) CPU usage, and (c) memory usage. We additionally identify the number of C2 IP:port endpoints a technique probed.


{\bf b. Quantifying the cost-effectiveness of our techniques.}
At a high level, we define the cost-effectiveness of each detection technique per family as the C2 detection success rate relative to the overhead cost. For each malware family $f$, we define the following:

\begin{itemize}[leftmargin=0pt, itemindent=1em]
    \item \textbf{Target  address set}: $X_f = \{x_1, x_2, \ldots, x_n\}$, where each $x_i$ denotes a C2 IP of family  $f$ explored in the experiment.
    
    \item \textbf{Explored ports}: $P(x_i)= \{p_1, p_2, \ldots, p_k\}$, representing the set of open ports for IP $x_i$ which was probed.
    
    \item \textbf{Detection techniques}: $M = \{m_1, m_2, \ldots, m_l\}$, where each $m_i$ refers to one of our detection techniques.

    \item \textbf{System Resources:}  $R = \{w_c, w_m$\}, where $w_c$ and $w_m$ refer to the CPU core and memory of the probing system.
\end{itemize}

Each detection technique $m_i \in M$ is characterized by the following parameters:

\begin{itemize}[leftmargin=0pt, itemindent=1em]
    \item \textbf{Packet intensity}:  $I(m_i) \in \mathbb{Z}^+$ is the total number of packets sent by technique $m_i$ to each to explore $X_f$. 
    \item \textbf{Detection success}:  $TotH_{m_i}(f)$ be the number of $x_i$ in $X_f$ which were successfully detected by technique $m_i$. 

    
    \item \textbf{Computational resource cost}:  $O(m_i)$ captures the cost with CPU and memory usage while deploying technique $m_i$. $O(m_i)$ is determined by the percentage of $R$ used for probing an IP $x_i$ on a port $p_i$ by a technique $m_i$.
    
\end{itemize}

\textbf{Cost-Effectiveness Score.} We introduce a  cost-effectiveness of each detection technique as follows.

{\em The per IP cost.} The probing cost incurred by technique $m_i$ when applied to IP address $x_i$ is denoted by ${C}_{m_i}(x_i)$ in Eq.~\ref{eq:cost_to_probe_an_ip}, where we multiply the open port count for $x_i$, the probing intensity of $m_i$, and the probing overhead for $m_i$. 


\begin{equation}
    {C}_{m_i}(x_i) = |P(x_i)| \cdot I(m_i) \cdot \mathcal{O}(m_i)
    \label{eq:cost_to_probe_an_ip}
\end{equation}




{\em The total cost.} The aggregated cost required for probing all members of $X_f$, set of C2 servers for family $f$, is denoted with ${TotC}_{m_i}(f)$ and calculated 
by Eq.~\ref{eq:TotalCost_to_explore_all_ips} as follows: 

\begin{equation}
    {TotC}_{m_i}(f) = \sum_{x_i \in X_f} C_{m_i}(x_i) 
    \label{eq:TotalCost_to_explore_all_ips}
\end{equation}


{\em The Cost-Effectiveness Score.} The cost-effectiveness score $E_{m_i}(f)$ of detection technique $m_i$ for detecting C2 servers of family $f$ is given by the following equation: 

\begin{equation}
    E_{m_i}(f) = \frac{TotH_{m_i}(f)}{{TotC}_{m_i}(f)} 
    \label{eq:cost_effective_score}
\end{equation}



\textbf{c. Combining techniques into \uber approaches.}
We combine the techniques in the \uber-approach for family $f$ as follows. We rank the techniques in descending order of their cost-effectiveness scores.
We can represent our  ordered techniques by $\mathcal{S}_f = \langle m_{r_1}, m_{r_2}, \ldots, m_{r_l} \rangle$, where $E_{r_{k}}(f) \geq E_{r_{k+1}}(f)$, for all $k = r_1, ..., r_l$
The \uber approach deploys the techniques following this ranking.

%% file: src/050-data_analysis_construct_multiprobe.tex
In this section, we conduct experiments to substantiate our methods using real-world data observations using our \textbf{Profile-DB}, defined earlier.
We derive parameters and finetune strategies for our methods. Note that the evaluation of our methods takes place in the next section with a distinct dataset (\textbf{Eval-DB}).

\subsection{\Module \moduleA: Source code analysis }
\label{sec:res_sc_analysis}
We collect C2 server source code from a public GitHub archive~\cite{R00tS3c2026ddosrootsec} (1K stars and 457 forks) and retain 256 IoT-related \repo. After normalizing and deduplicating them (as mentioned in \S\ref{subsec:module-a}), we obtain 235 unique \repo: 122 Mirai and 113 Gafgyt (a.k.a Qbot), the two dominant and widespread families~\cite{controleng2025iototmalware, zscaler2025, famera2025analyzing, paloalto_malware_report, redsky_intel_report_2023_01_20, huntress_mozi_iot_botnet}.
Our \mimok{semi-automated} analysis of these \repo identified three Mirai and four Gafgyt variants by communication workflow.
The analysis confirms that the five roles in \S\ref{sec:overview} are present across variants and identifies the operational parameters (timeouts, fallback paths, and termination messages) that \Module \moduleB later probes for. Appendix~\ref{sec:res_sc_analysis_appendix} reports the per-variant role matrix and the confirmation counts, and the codebases and findings are stored in SC-DB (\S\ref{sec:overview}, Table~\ref{tab:datasets}).

\subsection{\Module \moduleB. Automated profiling} \label{sec:automated-profiling-result}
We conduct experiments that generate profiling data to inform our detection techniques.



\textbf{a. Profiling C2 servers derived from binary activation.} Using the automated profiling pipeline (described in \S\ref{sec:automated-profiling}), we collected 7,310 recent IoT binaries from MalwareBazaar~\cite{MalwareBazaar}  on an hourly basis over Sept. 2025–Jan. 2026. The malware binaries span eight families and six architectures. As mentioned in \S\ref{sec:overview}, we initiate our Malware-DB dataset with these binaries and their metadata. 


The distribution of malware families in the Malware-DB dataset is skewed. For example, Mirai accounts for 85\% of our total collected binaries, while ChachaDDoS contributes a single binary. This is the natural distribution of what MalwareBazaar reports, not an arbitrary sampling on our part. It motivates us to profile the additional C2 IPs for families such as Mozi, Hajime, and Kaiji. Although the families are unevenly distributed, we report per-family results so that the aggregate is not dominated by the most populous one. We combine the variants of a family (e.g., Moobot, Yakuza, Miori, Satori) into their major family rather than reporting them separately, for two reasons: MalwareBazaar and most threat feeds label only major families, and variant attribution requires per-binary analysis, which is outside our scope (\S\ref{sec:background}).

In Table~\ref{tab:end-to-end-summary}, we report the collection and activation statistics per family.
We  activated 77\% (5,613) of the total 7,310 collected binaries, and 97\% (5,435 of 5,613) of the activated binaries connected to their C2 servers. Binary activation and their C2 connection rates also vary across the families. Notably, Gafgyt is at the top with 88\% activation rate, while the single ChachaDDoS binary did not attempt to connect even after being activated. SSHDoor 
is a backdoored SSH daemon that only connects to its server to send stolen credentials when it successfully captures a user’s login~\cite{eset_sshdoor_2013}. For Mozi and Hajime, our 5 and 6 binaries are found still in DHT peer discovery at the end of the activation window, and so no established C2 communication was logged.



\newlength{\colFam}\setlength{\colFam}{12mm}   
\newlength{\colColl}\setlength{\colColl}{15mm} 
\newlength{\colAct}\setlength{\colAct}{15mm}   
\newlength{\colConn}\setlength{\colConn}{17mm} 
\newlength{\colUniq}\setlength{\colUniq}{16mm} 

\begin{table}[ht]
\caption{Malware binary collection and activation in \Module \moduleB (dataset Malware-DB).
\emph{Activated} and \emph{Connected} are percentages of \emph{Collected}.
``--'' denotes the cases for which data is not available.}
\vspace{-5pt}
\label{tab:end-to-end-summary}
\centering
\setlength{\tabcolsep}{4pt}
\renewcommand{\arraystretch}{1.2}
\resizebox{\linewidth}{!}{%
\begin{tabular}{|l|c|c|c|c|}
\hline
\rowcolor[RGB]{90,240,110}
\textbf{Family} & \textbf{Collected} & \textbf{Activated} & \textbf{Connected} & \textbf{Uniq.\ C2s} \\
\hline
\hline
\cellcolor[RGB]{253,219,76} Mirai      & 6,197 & 81\%  & 79\% & 334 \\
\hline
\cellcolor[RGB]{253,219,76} Gafgyt     & 354   & 88\%  & 88\% & 38  \\
\hline
\cellcolor[RGB]{253,219,76} Kaiji      & 15    & 40\%  & 33\% & 2   \\
\hline
\cellcolor[RGB]{253,219,76} Mozi       & 5     & 100\% & --   & --  \\
\hline
\cellcolor[RGB]{253,219,76} Hajime     & 6     & 83\%  & --   & --  \\
\hline
\cellcolor[RGB]{253,219,76} SSHDoor    & 13    & 100\% & --   & --  \\
\hline
\cellcolor[RGB]{253,219,76} ChachaDDoS & 1     & 100\% & 0\%  & --  \\
\hline
\cellcolor[RGB]{253,219,76} Unknown    & 719   & 35\%  & 31\% & 33  \\
\hline
\hline
\rowcolor[RGB]{182,232,205}
\textbf{Overall} & \textbf{7,310} & \textbf{77\%} & \textbf{74\%} & \textbf{407} \\
\hline
\end{tabular}%
}
\end{table}

Interestingly, the 5,435 activated binaries that connected to their C2 servers reach a total of 407 unique C2 IPs: an average of roughly thirteen binaries per C2 IP. Our analysis shows that: (a) C2 servers are rare and consolidated, and (b) a single C2 endpoint could be contacted by binaries of target-hardware architecture. 

We find that our traffic disambiguation approach (Section~\ref{sec:automated-profiling})  could identify 88\% of the 407 C2 servers correctly.
We identify the remaining 12\% with additional verification. Importantly, among the 407 resolved C2 servers, only 284 (70\%) were live (at least one open port) when we profiled them. 
The remaining 123 were unreachable at the time, which is aligned with the observed "flaky" responsiveness~\cite{C2Miner-Davanian-2024,davanian2022malnet}.


While profiling the live C2 servers, we observe that 19\% \jami{X??} of Nmap scans fail due to firewalls or filtered ports. We profile all C2 IPs by probing their open ports as described in \S\ref{sec:automated-profiling}.

{\bf b. Additional C2 and benign server  profiling.} 
We perform the additional profiling to fill in the gap in the C2 profiling for the under-represented families (Mozi, Hajime, Kaiji) as described in \S4.2. 
We collect recently reported C2 IPs of these families from URLHaus~\cite{URLhaus} and VirusTotal~\cite{VirusTotal}: 15 Kaiji, 165 Mozi, and 105 Hajime. We exclude 33 C2 IPs with unresolved family labels (§\ref{sec:automated-profiling-result}). Together with the 374 labeled C2 IPs from \S\ref{sec:automated-profiling-result} (334 Mirai, 38 Gafgyt, and 2 Kaiji), the union yields 659 unique C2 IPs across five families, which we profile to produce C2 profile data. Note that SSHDoor and ChachaDDoS binaries  yield no C2 endpoint so we cannot consider them further. Overall, we find  514 (78\% of the 659) C2 servers live in our profiling. 

We also collect 8K live benign servers, refreshed daily over the same period as \Module \moduleB (Sept. 2025–Jan. 2026), from Censys~\cite{censys} and Shodan~\cite{shodan}. The IPs are drawn from twelve common services (e.g., SSH, Telnet, HTTP, DNS, honeypots, etc.), each contributing at least 650 servers. We verify our benign IPs with the \tifs: VirusTotal, Talos, or IBM X-Force~\cite{VirusTotal, talos_reputation, IBMXForce}. We store the profile data for both additional C2 and benign IPs in Profile-DB.

All probes and responses are logged in the Profile-DB that we use to develop our detection techniques.

\subsection{\Module \moduleC. Detection techniques } \label{sec:detection-technique-result}

We construct triggers and C2 signatures for each detection technique by analyzing the Profile-DB dataset.

\begin{table}[ht]
\caption{The distributions of triggers and C2 signatures of detection techniques across families. ``--'' denotes the cases for which data is not available.}
\label{tab:sign-summary}
\vspace{-0.2cm}
\centering
\setlength{\tabcolsep}{5pt}
\renewcommand{\arraystretch}{1.2}
\begin{tabular}{|l|r|r||r|r|}
\hline
\rowcolor[RGB]{90,240,110}
 & \multicolumn{2}{c||}{\textbf{Bot-to-C2 comm.}} & \multicolumn{2}{c|}{\textbf{Other detection tech.}} \\
\hline
\rowcolor[RGB]{182,232,205}
\textbf{Family} & \textbf{Trigger} & \textbf{Signature} & \textbf{Trigger} & \textbf{Signature} \\
\hline
\hline
\cellcolor[RGB]{253,219,76} Mirai  & 26 & 18 & 2 & 3  \\
\hline
\cellcolor[RGB]{253,219,76} Gafgyt & 3  & 4  & 2 & 4  \\
\hline
\cellcolor[RGB]{253,219,76} Kaiji  & -- & -- & 1 & 2  \\
\hline
\cellcolor[RGB]{253,219,76} Mozi   & -- & -- & 1 & 1  \\
\hline
\cellcolor[RGB]{253,219,76} Hajime & -- & -- & 1 & 1  \\
\hline
\hline
\rowcolor[RGB]{182,232,205}
\textbf{Overall} & \textbf{29} & \textbf{22} & \textbf{7} & \textbf{11} \\
\hline
\end{tabular}
\end{table}

We apply the signature-generation process, as described in \Module \moduleC, producing 36 triggers that elicit a C2 response and 33 C2 signatures across five detection techniques. The result is shown in Table~\ref{tab:sign-summary}.
Of these, 29 triggers and 22 C2 signatures are derived from the bot-to-C2 communication role (\role 5), reflecting protocol variation within and across binaries of Mirai and Gafgyt. The remaining 7 triggers and 11 signatures come from the other four roles (\roles 1–4), providing complementary detection signals beyond bot-to-C2 interaction. Trigger and signature details are stored in Signature-DB (\S\ref{sec:overview}). We pair up these triggers and 22 C2 signatures into detection techniques which we measure and combine in \name in \S\ref{sec:res_uber_approaches}.

Note that we were not able to generate bot-to-C2 triggers or signatures for three families, for two different reasons. First, for Mozi and Hajime, we were not able to observe them connecting to a C2 server (§\ref{sec:automated-profiling-result}), so no relevant trigger or C2 signature can be derived. We instead profile C2 IPs sourced from threat feeds, which yields the triggers and signatures for our other detection techniques. 
For other families, we derive triggers and signatures only from C2 communications that are replayable. 
Second, for Kaiji, we could also not derive  triggers and C2 signatures, because all the C2 communications of its  binaries are encrypted and are not amenable to a  replay-based approach. 

\setlength{\tabcolsep}{4.5pt}

\subsection{\Module \moduleD. \name generation }
\label{sec:res_uber_approaches}
To establish \name, we want to identify the best way to combine and prioritize our techniques and, here, we introduce a systematic approach to capture their cost effectiveness across families.

\textbf{a. The per-family detection rate of our five techniques.} 
We apply our detection techniques to the 514 live C2 servers in Profile-DB and measure how many servers each technique detects per malware family.

\begin{table}[ht]
\caption{Detection by techniques T1--T5 on C2 profile data from Module B.
\emph{Init.} = C2 IPs in Profile-DB; \emph{Live} = those with at least one open port when profiled.
Values are detection rates (\%) over live C2 servers.
}
\vspace{-5pt}
\label{tab:profiling_statistics}
\centering
\setlength{\tabcolsep}{4pt}
\renewcommand{\arraystretch}{1.2}
\resizebox{\linewidth}{!}{%
\begin{tabular}{|l|r|r||c|c|c|c|c|c|}
\hline
\rowcolor[RGB]{90,240,110}
 & \multicolumn{2}{c||}{\textbf{C2 Servers}} & \multicolumn{6}{c|}{\textbf{Detection Techniques (\%)}} \\
\hline
\rowcolor[RGB]{182,232,205}
\textbf{Family} & \textbf{Initial} & \textbf{Live} & \textbf{T1} & \textbf{T2} & \textbf{T3} & \textbf{T4} & \textbf{T5} & \textbf{Combined} \\
\hline
\hline
\cellcolor[RGB]{253,219,76} Mirai  & 334 & 230 & 49 & 22 & -- & -- & 73 & \textbf{80} \\
\hline
\cellcolor[RGB]{253,219,76} Gafgyt & 38  & 34  & -- & 24 & -- & 21 & 68 & \textbf{80} \\
\hline
\cellcolor[RGB]{253,219,76} Kaiji  & 17  & 12  & 34 & -- & -- & -- & -- & \textbf{34} \\
\hline
\cellcolor[RGB]{253,219,76} Mozi   & 165 & 149 & -- & -- & 87 & -- & -- & \textbf{87} \\
\hline
\cellcolor[RGB]{253,219,76} Hajime & 105 & 89  & -- & -- & 85 & -- & -- & \textbf{85} \\
\hline
\hline
\rowcolor[RGB]{182,232,205}
\textbf{Overall} & \textbf{659} & \textbf{514} & \textbf{23} & \textbf{12} & \textbf{40} & \textbf{1} & \textbf{37} & \textbf{82} \\
\hline
\end{tabular}%
}
\end{table}

In Table~\ref{tab:profiling_statistics}, we report the per-family detection rates. The finding is that no single technique dominates for all families, and every technique shows its unique strength across families. For example, T5 (bot-to-C2 replay) is strongest for Mirai (73\%) and Gafgyt (68\%) but detects none of Kaiji or the P2P families. \mimok{It does not work for Mozi, Hajime, and Kaiji because Signature-DB does not have relevant triggers and C2 signatures}. By contrast, T3 (proliferation) is the only effective technique for Mozi (87\%) and Hajime (85\%) but detects no Mirai, Gafgyt, or Kaiji server. Similarly, T1 (admin login) contributes only to Mirai (49\%) and Kaiji (34\%); T4 (IP deduplication) fires only on Gafgyt (21\%). Finally we see that the complementary structure pays off: combining the per-family techniques raises detection to 82\% overall, versus 40\% for the best single technique.

\begin{table}[ht]
\caption{The cost-effectiveness of our techniques across malware families, measured as detections per unit cost. Higher values indicate higher detection efficiency. Binary activation (Bin.\ Act.) scores poorly because of its high cost. }
\vspace{-5pt}
\label{tab:method-effectiveness-res}
\centering
\setlength{\tabcolsep}{5pt}
\renewcommand{\arraystretch}{1.2}
\begin{tabular}{|l|c|c|c|c|c||c|}
\hline
\rowcolor[RGB]{90,240,110}
\textbf{Family} & \textbf{T1} & \textbf{T2} & \textbf{T3} & \textbf{T4} & \textbf{T5} & \cellcolor[RGB]{250,200,250}\textbf{Bin.\ Act.} \\
\hline
\hline
\cellcolor[RGB]{253,219,76} Mirai  & 0.638 & 0.293 & --    & --    & 0.037 & \cellcolor[RGB]{220,200,225} 0.003 \\
\hline
\cellcolor[RGB]{253,219,76} Gafgyt & --    & 0.297 & --    & 0.130 & 0.272 & \cellcolor[RGB]{220,200,225} 0.002 \\
\hline
\cellcolor[RGB]{253,219,76} Kaiji  & 1.724 & --    & --    & --    & --    & \cellcolor[RGB]{220,200,225} 0.110 \\
\hline
\cellcolor[RGB]{253,219,76} Mozi   & --    & --    & 7.963 & --    & --    & \cellcolor[RGB]{220,200,225} --    \\
\hline
\cellcolor[RGB]{253,219,76} Hajime & --    & --    & 5.790 & --    & --    & \cellcolor[RGB]{220,200,225} --    \\
\hline
\end{tabular}
\end{table}

{\bf b. The computational cost: our approach vs. binary activation.}
We measure the cost of our approach and compare it against that of the binary activation approach in practice. We use a Google VM with 16 CPU cores and 32 GB RAM running Ubuntu 22.04 LTS. Our techniques used 0.38\% CPU and 11.86 MB of memory, whereas the binary activation approach used 6.14\% CPU and 142.41 MB of memory, incurring {\bf 16$\times$ higher CPU usage} and {\bf 11$\times$ higher memory usage}. Additionally, in terms of execution time, our approach is 45$\times$ faster than the binary activation approach.

\textbf{c. Computing the cost-effectiveness score.} We calculate the cost-effectiveness score of the detection techniques for each family as described in \Module \moduleD. 
In Table~\ref{tab:method-effectiveness-res}, we show the cost-effectiveness of the detection techniques across malware families. Although the scores differ by family, all applicable techniques outperform binary activation-based active probing by orders of magnitude. For instance, T1: Admin. is 213$\times$ more cost-effective, and T2: Susp. Host. is 149$\times$ more cost-effective than Bin. Activ. For Mozi and Hajime, T3: Prolif. is the only applicable technique as described earlier, with scores of 7.96 and 5.79, respectively.

\setlength{\tabcolsep}{10pt}
\begin{table*}[t]
\centering
\caption{Our \uber approach significantly outperforms the baselines in C2 server detection for across five major IoT families. Reminder: T1: admin login, T2: suspicious file hosting, T3: proliferation, T4: deduplication, and T5: our improved playbook; Baseline 1: prior replay-based approach; and Baseline 2: binary activation. Percentages are calculated on \textit{Live Servers}.}
\vspace{-5pt}
\label{tab:method-evaluation-res}
\resizebox{\textwidth}{!}{
\begin{tabular}{|c|c|c|c|c|c|c|c|c|c|c|}
\hline
\rowcolor [RGB]{90,240,110} \textbf{Family} &
\multicolumn{2}{c|}{\textbf{C2 Servers} } &
\multicolumn{6}{c|}{\textbf{Our Detection Techniques}} &
 \multicolumn{2}{c|}{\cellcolor[RGB]{250,200,250} \textbf{Prior Approaches} }\\ 
\hline
\rowcolor[RGB]{253, 219, 76} & \textbf{Initial} & \textbf{Live}& \textbf{T1} & \textbf{T2}  & \textbf{T3} &
 \textbf{T4}  & \textbf{T5}   & \textbf{\uber} & \textbf{Baseline 1} & \textbf{Baseline 2}\\
\hline
Mirai  & 194 & 130 & 50\% & 21\% & -- & -- & 72\% & \cellcolor[RGB]{242,236,196} \textbf{84\%} & 68\% & 75\%\\
Gafgyt & 52  & 35  & -- & 29\% & -- & 31\% & 89\% & \cellcolor[RGB]{242,236,196} \textbf{97\%} & 89\% & 89\%\\
Kaiji  & 25  & 11  & 45\% & -- & -- & -- & -- & \cellcolor[RGB]{242,236,196}\textbf{45\%} & -- & 18\%\\
Mozi   & 140 & 123 & -- & -- & 92\% & -- & -- & \cellcolor[RGB]{242,236,196}\textbf{92\%} & -- & --\\
Hajime & 132 & 124 & -- & -- & 90\% & -- & -- & \cellcolor[RGB]{242,236,196}\textbf{90\%} & -- & --\\
\hline
\rowcolor[RGB]{182,232,205} Overall & 543 & 423 & 17\% & 9\% & 53\% & 3\% & 30\% & \textbf{88\%} & 28\% & 31\%\\
\hline
\end{tabular}
}
\end{table*}

\setlength{\tabcolsep}{10pt}
\begin{table*}[t]
\centering
\caption{Evaluation of false positives on 2,500 benign servers spanning twelve common services. Note: Values represent the raw count of servers incorrectly flagged as malicious. Reminder: T1: admin login, T2: suspicious file hosting, T3: proliferation, T4: deduplication, and T5: our improved playbook; Baseline 1: prior replay-based approach; and Baseline 2: binary activation.}
\vspace{-5pt}
\label{tab:method-benign-res}
\resizebox{\textwidth}{!}{
\begin{tabular}{|c|c|c|c|c|c|c|c|c|c|c|}
\hline
\rowcolor [RGB]{90,240,110} \textbf{Services} &
\multicolumn{2}{c|}{\textbf{Benign Servers} } &
\multicolumn{6}{c|}{\textbf{Our Detection Techniques}} &
 \multicolumn{2}{c|}{\cellcolor[RGB]{250,200,250} \textbf{Prior Approaches} }\\
 \hline
\rowcolor[RGB]{253, 219, 76} & \textbf{Initial} & \textbf{Live}& \textbf{T1} & \textbf{T2}  & \textbf{T3} &
 \textbf{T4}  & \textbf{T5}   & \textbf{\uber} & \textbf{Baseline 1} & \textbf{Baseline 2}\\
 \hline
\rowcolor[RGB]{182,232,205} \textbf{\textit{12 services}} & 2,500 & 2,500 & 2 & 0 & 0 & 0 & 7 & \textbf{9} & 10 & 0\\
\hline
\end{tabular}
}
\end{table*}

\textbf{d. \name approaches for families.} We combine the detection techniques applicable to each family based on their cost-effectiveness scores to develop the \name approaches for that family. For example,  the \name approach for Mirai incorporates the following sequence of techniques: (\textit{T1: Admin. → T2: Susp. Host. → T5: PBook}). For Gafgyt, the sequence is (\textit{T2: Susp. Host. → T5: PBook → T4: IP Dedup.}). In the case of Kaiji, we exclusively use \textit{T1: Admin.} for cost-effective probing. Lastly, for both the Mozi and Hajime families, the only applicable detection technique is \textit{T3: Prolif.}, which forms their respective \name approach.

%% file: src/060-evaluation.tex
Here, we evaluate our family-optimized \uber approaches in terms of detection accuracy, precision, and recall. We apply our approaches to our ground-truth Eval-DB dataset, collected in \textbf{Feb. 2026 and Mar. 2026, which is distinct from the Profile-DB} that we used for tuning our approaches.


\miii{If we already described this, we could shrink things.} \mim{yes, the approach is the same as the training data collection, and also describe data from high level in overview. The following data details appears nowhere.}
We collect 244 of the 543 C2 servers from our automated C2 profiling pipeline by activating 2,880 malware samples over this period, while the remaining 299 servers are sourced from \tifs~\cite{URLhaus, threatfox, VirusTotal}. These C2 servers cover five major IoT families and their variants.
As shown in Table~\ref{tab:method-evaluation-res}, among the total 543 C2 IP addresses, 78\% (423) were live with at least one open port when probed.


The 2,500 benign servers in Eval-DB are obtained on a daily basis from the Internet-wide scanning platforms Censys~\cite{durumeric2015censys} and Shodan~\cite{shodan}. These servers span twelve common services (e.g., SSH, Telnet, HTTP, and DNS) and include honeypots. To ensure their benign nature, we verify them using popular threat feeds and IP reputation platforms~\cite{VirusTotal, talos_reputation, IBMXForce}. During probing, we confirm that all of them are live; each has at least one open port and responds on its advertised services.


In our comparison, we use two baseline approaches, each aligning with established C2 detection methods. \textbf{Baseline 1: Replay-based approach}. This represents prior packet-replay-based detection approaches that replay captured packets from C2 communications~\cite{nappa2014cyberprobe, alam2026botscan}. Although we also consider a method similar to our technique T5, our T5 is superior because we introduce probing context and account for non-trivial C2 communication behaviors, such as interaction gaps over time. \textbf{Baseline 2: Binary activation and re-direction}. This approach activates malware binaries and redirects their traffic to targeted IP addresses for probing~\cite{C2Miner-Davanian-2024, MalNet-Davanian22}. However, it requires activating a binary for each IP:port probe, and sometimes the appropriate binary is unavailable. For example, for C2 IP addresses collected from \tifs, we depend only on the binaries present in our Malware-DB, as these IPs do not come with their associated binaries.


We report the detection results for C2 and benign servers in Table~\ref{tab:method-evaluation-res} and Table~\ref{tab:method-benign-res}, respectively. The key takeaways are as follows.

\textbf{Result 1: Our Multiprobe approach finds nearly three times as many live C2 servers as the best baseline.} 
There are 423 live C2 servers in total. Our Multiprobe approach detects 373 of them (88\%). Binary activation detects 131 (31\%). Packet replay detects 119 (28\%). Note that we report recall over live servers, since no probing method can elicit a response from an offline host. Measured instead over the full candidate set of 543 C2 IP:port pairs supplied to each system, \name confirms 373 (69\%), binary activation 131 (24\%), and packet replay 119 (22\%); the relative advantage is unchanged under either denominator. Our precision is 98\%, yielding only 9 false positives out of 2,500 benign servers (Table~\ref{tab:method-benign-res}). This gives us an F1 score of 93\%. The two baselines achieve F1 scores of 48\% and 42\%. We discuss the reason for this wide performance gap in \mimok{Result 2 \& 3}.
\miii{Below were?} \mim{Result 2 describes the reason for missing Mozi and Hajime by baselines.}

\textbf{Result 2: Two families are out of reach for prior approaches.} 
Mozi and Hajime account for 247 of the 423 live servers. Neither baseline detects a single server in these families. Baseline-1 lacks relevant triggers and C2 signatures (\S\ref{sec:detection-technique-result}). For Baseline-2, DHT bootstrapping resolves a different set of peers in each activation session, so no fixed endpoint is resolved whose traffic can be redirected to the target. Our proliferation technique (T3) detects 225 of the 247 servers (91\%). Specifically, it finds 113 of 123 Mozi servers and 112 of 124 Hajime servers. These 225 servers represent 53\% of all live C2 servers in our evaluation.

\textbf{Result 3: We detect 17 more C2 servers even for baseline-compatible families.} 
Mirai, Gafgyt, and Kaiji are the three families all approaches  can detect. Even if we focus on these families, our approach still outperforms the competition: it detects 148 of 176 servers (84\%), while the binary activation  and replay approaches detect 131 (75\%) and 119 (68\%) binaries respectively. 
The performance gap is widest for Kaiji with 11 servers: (a) encryption defeats the replay approach entirely, (b) binary activation finds only 2, and (c) our admin login technique (T1) detects 5 live servers.

\textbf{Result 4: No single role-based technique works across all families.} 
The effectiveness of each technique varies across families. 
The  T3 technique detects 91\% of servers in the two families it covers, but none in the other three. The T5 technique reaches 76\% across Mirai and Gafgyt, but fails completely in the P2P families. T1 is the only technique that detects Kaiji.  
Furthermore, the techniques often provide complementary detection.
In addition, combining the techniques is critical:
no single technique exceeds 225 servers (53\%). 
\mimok{Applying family-optimized \name} increases \mimok{the overall} detection to 373 (88\%).
\miii{Is this selecting the right technique or taking the union of all techniques?} \mim{has it been improved?}
For Mirai, detection rises from 94 servers (the best single technique) to 109. For Gafgyt, it rises from 31 to 34.

\textbf{Result 5: Replay-based detection has a structural ceiling, and our other roles break through it.}
Our improved playbook  technique (T5) detects 125 servers, compared to 119 servers of the prior replay-based approach (Baseline 1). This improvement manifests  in Mirai (94 versus 88), whose dynamic fields and multi-step exchanges defeat the exact token matching that Baseline 1 uses.
By contrast,  T5 and Baseline 2 perform identically for Gafgyt. Refinements to replay can only go so far, however. Of the live servers in Mirai, Gafgyt, and Kaiji, 8\%, 2\%, and 100\% respectively used encrypted C2 communication, which a replay-based method cannot reproduce. A further 20\% of live Mirai servers and 9\% of live Gafgyt servers had no active bot-to-C2 communication when we probed them. Together, these account for 51 of the 176 live servers in these three families. \mimok{None of these live C2 servers were detectable by probing with bot-to-C2 communication.} \miii{I can't understand the previous line. Replace, these, them, be specific} Our other techniques \mimok{(T1 to T4)} \miii{Check}\mim{T3 contributes none. So correct one will be T1, T2, T4, but the current version is also okay} recover 23 servers: 15 Mirai, 3 Gafgyt, and 5 Kaiji. This is the most direct evidence for our central claim: {\bf a C2 server that is temporarily unresponsive to a bot-to-C2 communication may still engage in its other roles, and we can exploit the engagement to detect them.
}.
\miii{If this is our central claim, maybe we should explain it properly}

Finally, \mimok{\textbf{once the evaluation is completed,} we incorporate the binaries and their metadata found in this section into Malware-DB as our cumulative collection record}.
\miii{Not sure what this means, it is rather confusing, and possible dangerous: Could someone misinterpret this as mixing testing and training? Drop OR maybe say: "Once our evaluation is completed, we incorporate any novel signatures and knowledge as we move on to the next section, where we deploy our method in real-wordl case study.} \mim{done.}

%% file: src/070-case_study.tex
We apply our family-optimized \emph{\uber} approaches in the wild to conduct a large-scale C2 identification study across major IoT malware families. Our goal is to verify whether \uber can uncover C2 servers that are still unknown to popular \tifs.

\textbf{Experiment Overview.}
At a high level, the case study consists of the following steps:
(i) identifying candidate target subnets for a given malware family,
(ii) performing a full port scan to establish host liveness,
(iii) applying the corresponding family-wise \uber to each live IP:port pair to detect C2 servers, and
(iv) validating detected C2 servers using popular threat intelligence feeds.

\begin{figure}[ht]
    \centering
    \vspace{-5pt}
    \includegraphics[width=\columnwidth]{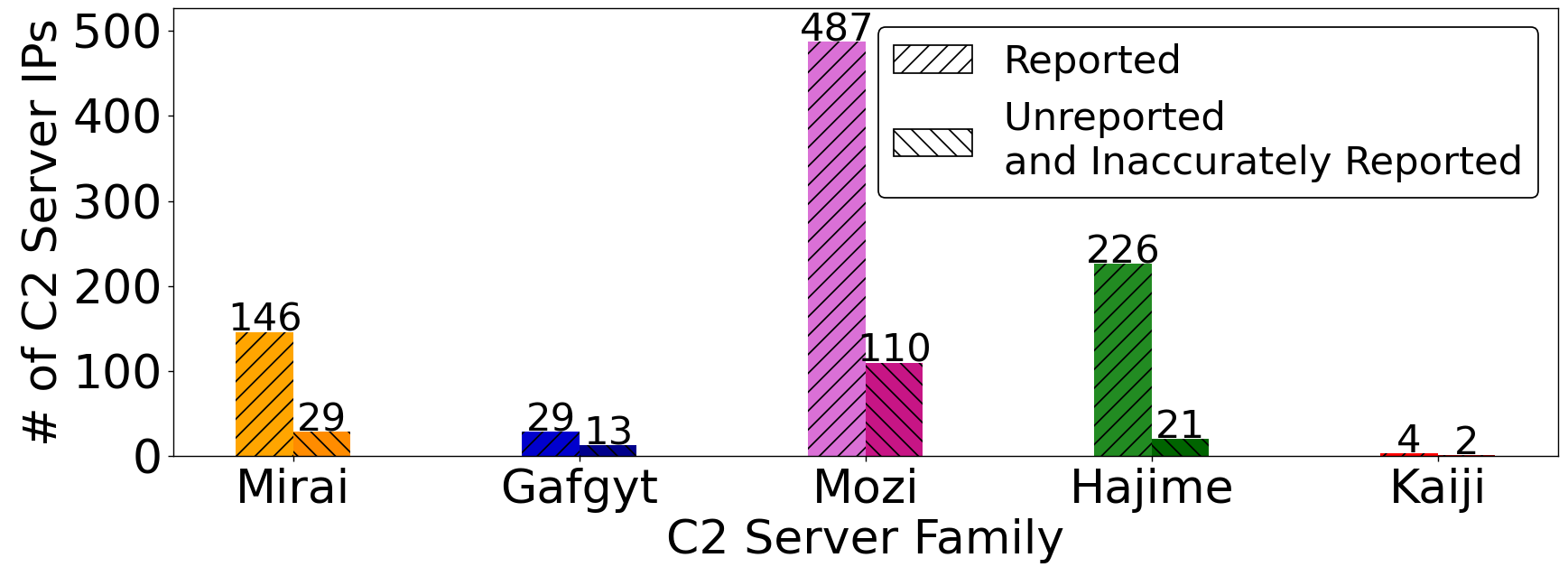}
    \caption{Cross-family coverage: the distribution of our live \hosts across malware families. The second bar in each pair shows the previously unreported \hosts.}
    \label{fig:family_distribution}
    \vspace{-10pt}
\end{figure}

\textbf{Target Space and Liveness Filtering.}
Following prior evidence of subnet-level C2
locality~\cite{xu2014autoprobe,nappa2014cyberprobe}, we explored 877
\textsf{/24} subnets over one month, each containing at least one IP recently
reported on URLHaus~\cite{URLhaus} and VirusTotal~\cite{VirusTotal} across five
IoT malware families, so our selection is driven entirely by recent community
reports. The resulting distribution is 161 Mirai, 38 Gafgyt, 430 Mozi, 232
Hajime, and 16 Kaiji. We check liveness with Masscan~\cite{masscan} and treat a
host as live if it has at least one open port. Some hosts expose over 1,000 open
ports, so we restrict probing to the top 20 ports historically associated with
each malware family, derived from C2Store~\cite{C2Store-Vivek-2023}. This
reduces overhead while preserving coverage, giving a total exploration space of
4.2M IP:port pairs.

\textbf{Detection and Verification.}
For each live IP, we apply the appropriate \uber with early stopping to reduce unnecessary interactions. Detected C2 servers are immediately verified against VirusTotal with a threshold of three threat-engine reports, ThreatFox, and IBM-X-Force~\cite{threatfox, IBMXForce}. Servers absent from all feeds are labeled as unreported. To ensure these "unreported" servers are not false positives, we perform an initial manual verification by inspecting their service banners and protocol responses. We then re-query the \tifs after a one-week delay. 

Across the search space, we identify 1,067 live C2 servers, of which 175 (17\%) are previously unreported at the time of detection. \textbf{Notably, 102 of these 175 servers (58\%) were reported to the \tifs a week after our initial detection.} This delayed confirmation highlights that our approach identifies live C2 infrastructure before it becomes publicly known, acting as a preemptive early-warning system. 
The detections span all families: 175 Mirai, 42 Gafgyt, 6 Kaiji, 597 Mozi, and 247 Hajime C2 servers (Fig.~\ref{fig:family_distribution}). These results demonstrate that the proposed \name approach scales effectively in the wild, uncovering previously unseen C2 infrastructure across diverse malware families.

%% file: src/080-related_work.tex
To our knowledge, no prior work combines protocol-informed, multi-channel active probing for IoT C2 discovery. We review related efforts that address individual aspects of this problem.

\textbf{a. Malware-activation-based active probing.}
Some prior works \cite{C2Miner-Davanian-2024, MalNet-Davanian22} discover IoT C2 servers by executing malware binaries in a sandbox and redirecting the resulting C2 traffic to a target IP of interest. These approaches work well for hierarchical botnets, where each binary maps to a fixed C2 endpoint. However, they are insufficient for P2P families like Mozi and Hajime. In these families, bots resolve peers dynamically through DHT bootstrapping, so each activation session yields a different set of peers and no single C2 IP can be assumed per binary. Other activation-based methods~\cite{darki2020riotman, alrawi2021circle, antonakakis2017understanding, nadji2011networkgames, farinholt2017catch} identify C2 servers tied to a given binary but cannot probe a user-specified target IP. Across all of these works, the cost of running full malware sandboxes per probe limits their use at scale.


\textbf{b. Packet-replay-based active probing.}
The second line of work~\cite{nappa2014cyberprobe, gu2009active, xu2012peerpress} replays captured bot-to-C2 registration packets to probe target IPs and identify C2 servers from the responses. These methods work for simple protocols but fail when the bot-to-C2 registration  uses encryption, dynamic fields, or custom protocols. To handle such cases, later works~\cite{xu2014autoprobe, stevens2024blueprint, borzacchiello2019reconstructing} apply symbolic execution to the malware binary to generate replayable packets and matching signatures automatically. Symbolic execution is expensive and suffers from path explosion, limiting  their applicability in a broader aspect. More fundamentally, the dependence on the solely bot-to-C2 registration blocks these approaches to detect C2 servers that are unresponsive to their bots.


\textbf{c. Protocol-reverse-engineering-based active probing.}
A third line of work~\cite{herwig2019measurement, bock2023end, caballero2009dispatcher} reverse-engineers malware binaries to recover the bot-to-C2 registration protocol and then emulate them in probing for live C2 servers and peers. This approaches were used in measurement study for IoT P2P botnets such as Hajime and Mozi. The cost, however, is paid per family: each new family or variant requires its own reverse engineering and protocol re-implementation, which limits how broadly the approach can be applied. The dynamic nature of P2P peer responses adds further difficulty, since the same protocol probe can yield inconsistent results across sessions.

\textbf{d. C2 fingerprinting and malware behavioral profiling.}

A few works~\cite{zhang2020iot, radware2016mirai, cdxy2016miraiTrafficFingerprint}
report Mirai-specific signatures derived from the source leak, but stop at
documentation: they neither identify the probes that elicit these signatures
from a live server nor operationalize them into a detection method. Other
studies document behaviors such as binary hosting in Mirai and Gafgyt or
HTTP-based propagation in Mozi~\cite{unit422019miraiGafgytCampaigns,
uptycs2021miraicodeReuseGafgyt, elastic2022moziThreatData}, but each is limited
to one campaign and does not generalize its observations into a probing
strategy. A separate line of work~\cite{sosnowski2022active, althouse2020jarm,
theofanous2024fingerprinting, hunt2026practical, adhikari2024c2prober,
netlas2024c2hunting} fingerprints server-side properties such as banners, TLS
certificates, and login panels, matching them against captured traffic for
intrusion detection. These approaches identify C2 servers from observed traffic
and never engage a server to elicit a response.

%% file: src/090-discussion.tex
We discuss the practical impact, generality, robustness, and limitations of our work.

\textbf{a. Practical Impact.}
Our work addresses a missing capability in defending against botnet-based cybercrime by jointly analyzing C2--bot communication, server-side behavior, and architectural fingerprints. This multi-signal design enables more resilient C2 identification than single-channel approaches. The system is directly deployable and leverages IP- and port-level reputation, behavioral statistics, and family-specific probing strategies. We plan to open-source the codebase and continuously update the knowledge base using data from our automated profiling pipelines.

\textbf{b. Generality across families and variants.} Our evaluation shows the approach is effective across five major IoT malware families. While not universally applicable, the principles of protocol-informed probing and behavioral fingerprinting are likely to extend to any family with structured or persistent C2 behavior; covering a new family requires profiling its protocol semantics and updating the corresponding Multiprobe sequence. Variants are where replay becomes expensive, since each can alter the registration exchange and signatures must be re-derived: that role alone needed 26 triggers for Mirai against 3 for Gafgyt (Table~\ref{tab:sign-summary}), while our other four roles needed 7 across all five families. Those roles reflect how an operator runs a server, not which variant it speaks, so they should absorb variant churn better than replay.

\textbf{c. Data Representativeness.}
Our automated pipelines collect and activate malware binaries on an hourly basis, enabling near-real-time discovery and profiling of emerging C2 servers. Detected C2s are validated against multiple threat intelligence feeds, providing practical ground truth and increasing confidence in the correctness of our results despite inherent feed limitations.

\textbf{d. Robustness and Evasion.}
By relying on multiple independent signals, our approach reduces susceptibility to trivial evasion and increases the cost for attackers, who would need to substantially alter server behavior or protocol semantics. While evasion remains possible, continuous profiling enables rapid adaptation to evolving threats.


\textbf{e. Identifying target IPs and port numbers.}
The question of where to look for live C2 servers is an important but orthogonal question to our work. The question involves the identification of the IP:port pairs that are more likely to host C2 servers.
Resolving this issue is a problem in its own right with several research efforts~\cite{C2Store-Vivek-2023} and online platforms~\cite{VirusTotal, MalwareBazaar}
providing historical information on C2 servers and sometimes on the ports they have used. 

We hope to have convinced the reader that even with a given IP:port target eliciting a response from  a C2 server is not a trivial problem, which is our focus.

\textbf{f. Could we be reporting sinkholes?} Researchers run sinkholes that implement the registration protocol, and seized servers are sometimes kept running as sinkholes; a detector relying on registration alone cannot distinguish these from live C2 servers. We find this unlikely in our results. None of our unreported servers appear on public sinkhole or takedown lists (Shadowserver~\cite{shadowserver}, abuse.ch~\cite{abusech}), and none resolve to known sinkhole infrastructure in rDNS, WHOIS, or ASN records. We also never report a server based on the TCP handshake alone. More importantly, a sinkhole emulates registration; it does not host loaders, push executables, or expose the operator's admin interface. In our case study, 844 of 1,067 detections (79\%) come from the proliferation role, which requires the server to send us a malware binary.

\noindent\textbf{Ethical considerations.} In our experiments, every binary runs inside an isolated sandbox that filters outbound traffic, so an activated bot cannot scan, infect, or attack anyone during analysis, and we never execute a command that a C2
server sends. Our probes are deliberately minimal: we never attempt admin
credentials, we read directory listings but never upload or alter files, and we
replay only bot-side registration packets, which carry no commands. We
rate-limit probing so that no server is overwhelmed, and we avoid exploitation,
denial-of-service actions, and any modification of remote system state. We
informed our institution and our cloud provider before starting the work.
Finally, we notify the networks hosting the infected machines we identify so
they can remediate. Appendix~\ref{app:ethics} gives our full protocol.

%% file: src/091-limitation_and_future_work.tex
Our source-code analysis covers Mirai and Gafgyt, the families with the most
public code; for the rest we establish roles empirically. Mozi and Hajime rest
on a single role, so a change in their proliferation behavior would remove our
only signal, and registration signatures must be refreshed as protocols evolve.
We measure recall against labeled ground truth, so C2 servers that no feed or
binary revealed are invisible to us, and our precision on 2,500 benign servers
will not hold at Internet scale, where the benign-to-malicious ratio is far less
forgiving. We plan to add binary reverse engineering so
encrypted protocols come within reach of replay, to probe from multiple source
addresses and catch the silent drops T4 cannot observe, and to track detected
servers over time. We also plan to report detected infrastructure to hosting
networks, and to test whether role profiles distinguish sinkholes from live C2
servers.

%% file: src/100-conclusion.tex



We presented MultiProbe, a family-centric active probing approach that detects
IoT C2 servers through the operational roles a server performs beyond serving
its bots. Analyzing 235 unique C2 codebases, we identified four such roles:
admin login, file hosting, proliferation, and IP deduplication. We turned each
into a detection technique, which we combine per family by cost-effectiveness.
MultiProbe detects 88\% of live C2 servers at 98\% precision, against 31\% for
the closest baseline, and it reaches two families that prior approaches miss
entirely. Deployed over 4.2M IP:port pairs, it uncovered 1,067 live C2 servers,
175 of them unreported. A C2 server that will not talk to a bot still answers in
its other roles, and that is what makes it detectable.

%% file: src/110-appendix.tex
\section{Open Science}
\label{sec:openscience}
We support open science and share our artifacts with the research community. We release our source-code analysis data, our automated binary profiling tool, and the profiles we generated for C2 and benign servers. We also share the triggers and C2 signatures of the techniques, and detected C2 IP:port from our case study upon request from researchers. However, we do not redistribute the binaries themselves; we only share the hash of the collected malware that can be downloaded from MalwareBazaar by hash.

We treat the probing tool differently. The tool is capable of probing and engaging with arbitrary servers, and it could be misused to attack or to interact with live botnet infrastructure. We therefore release it on request to the security research community, and we verify the affiliation and intended use of each requester. An anonymized copy is available to reviewers during the review period.

\section{Technical Details of Our Methodology}
\label{app:methodology}

This appendix gives the implementation detail behind the four modules of
\S\ref{sec:method}, so that each part can be reproduced on its own. Fig.~\ref{fig:appendix-methods} shows the end-to-end process.

\subsection{Module A: Source-Code Analysis}
\label{app:module-a-method}

After collecting and deduplicating codebases (\S\ref{subsec:module-a}.a), we 
automatically extract the socket-connection-relevant code. We locate every call 
that creates or accepts a network socket; each such call is a communication 
point. For each point, we keep the subroutines that read from or write to its 
socket, along with the buffer comparisons and dependent branches 
(\S\ref{subsec:module-a}.b). Because a C2 server usually has several 
communication points, each serving a different role, this step reduces a full 
codebase to a small set of readable snippets, making manual role assignment 
tractable.

We then manually analyze the extracted snippets to assign a role to each. We 
inspect specific code behaviors to discover the five roles:
\begin{itemize}
    \item \textbf{Bot-to-C2 communication (Role~5):} We examine registration 
    messages from the bot, which often contain system-specific information 
    (IP, port, architecture, or embedded codes), and track how this 
    information is processed, stored, and used. We also observe follow-up 
    socket interactions like beaconing and sending commands to the bots.
    \item \textbf{Admin login (Role~1):} We identify banner sharing and user 
    credential authentication logic.
    \item \textbf{File hosting (Role~2) and Proliferation (Role~3):} We observe 
    hardcoded file paths and how they are used. Listing files in a directory 
    and serving them upon request indicates file hosting, while pushing a file 
    immediately upon connection indicates proliferation.
    \item \textbf{IP deduplication (Role~4):} We investigate how the server 
    manages connections from bots, such as rejecting duplicate connections.
\end{itemize}

A snippet set that matches no role is left unassigned. For each assigned role, we then record what a prober needs to know: the 
payload the server expects, the reply it returns, the timeout it enforces on a 
silent client, and the message it sends before closing. These are the 
parameters Module~B probes for. Table~\ref{table:sc-analysis} reports role 
coverage per family, and we store the parameters themselves in SC-DB 
(\S\ref{sec:overview}).

\subsection{Module B: The Profiling Pipeline}
\label{app:module-b-method}

\begin{figure}[t]
  \centering
  \includegraphics[width=\linewidth]{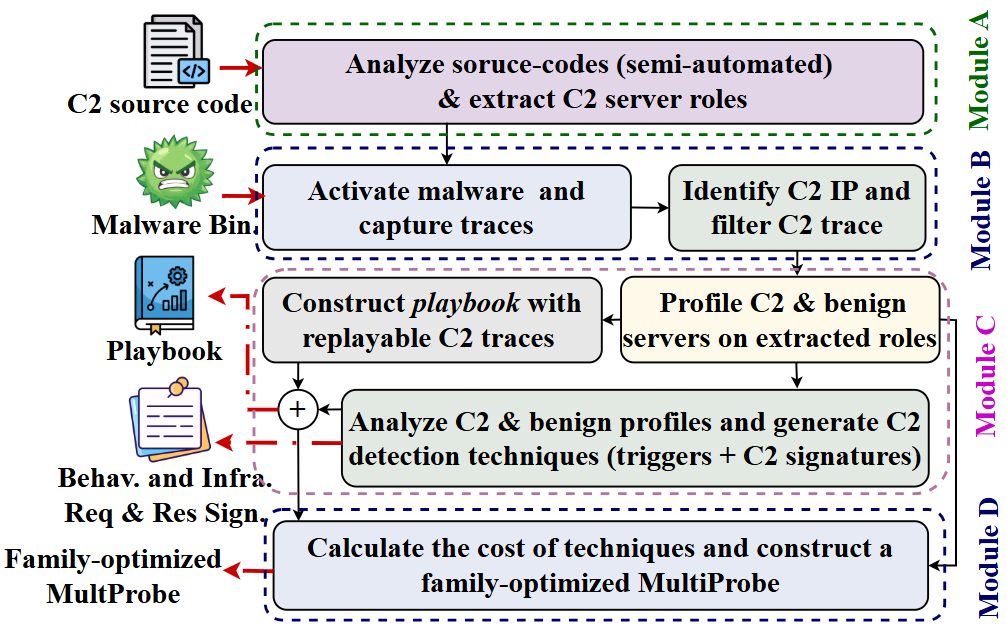}
  \caption{End to end \name construction}
  \label{fig:appendix-methods}
\end{figure}

\Module \moduleB of Fig.~\ref{fig:appendix-methods} shows the automated profiling pipeline, which runs unattended every hour. 

We collect binaries by querying the MalwareBazaar API for recently reported 
hashes. We download the binaries and their metadata, such as family and 
architecture. Because this feed metadata sometimes disagrees with the binary 
itself, we use the Linux \texttt{file} command to read the true architecture 
and endianness from the ELF header. We build QEMU-based Docker images with a 
Linux root filesystem for six architectures (ARM, MIPS, MIPSEL, PPC, SH4, and 
SPARC). Once we verify a binary's architecture and confirm it is in our scope, 
we assign it to the matching sandbox, run it for 30 minutes, and capture the 
generated traffic with TShark.

To ensure safe execution, we enforce containment at the network level: we 
rate-limit outbound traffic and block outbound scanning or spoofed DDoS 
packets. However, we allow the binary's normal TCP handshakes to pass through 
so that we can capture the traffic and identify its C2 endpoint in the next step. 
We also never execute a command that the server sends back.

We analyze the captured traffic using C2Miner's algorithm and verify the top-ranked candidates with VirusTotal. Once we identify the C2 endpoint, we extract the bot-to-C2 communication flow from the capture. We then profile the C2 server's IP. We discover all open ports using Nmap and confirm them with Masscan. For each open port, we apply the following five probes:

\begin{enumerate}
  \item \textbf{Idle client.} We connect and send nothing, recording whether the server speaks first, what it sends, and how long it waits before closing.
  \item \textbf{Replay.} We replay the captured bot-side packets in order, preserving the gaps between them.
  \item \textbf{Non-bot payload.} We send a short benign payload that no bot would send, such as a newline or an HTTP GET.
  \item \textbf{Duplicate connection.} We open a second connection from the same source address while the first is still open.
  \item \textbf{File listing.} On web and FTP ports, we run HTTP enumeration and an FTP anonymous login, and retrieve a small sample of what is exposed.
\end{enumerate}

{\bf C2 Traffic Disambiguation.} An activated binary talks to many endpoints: it scans, it resolves names, and it
contacts its C2 server. We separate the last from the rest with the algorithm of
C2Miner~\cite{davanian2022malnet, C2Miner-Davanian-2024}, whose implementation is
public~\cite{cnchunter}. The score below captures its intuition; the exact
statistical model is in the implementation.

We keep the TCP traffic and count the packets exchanged with every destination
IP:port. DNS answers are resolved to the endpoints they name, so a server
reached by name is counted like any other. We count repeated failed lookups
separately, since a bot that keeps asking for a name it cannot resolve is still
revealing its C2 domain, and we keep those lookups as additional candidates for
verification. We then score each endpoint. A C2 endpoint is contacted
persistently, on a port the binary does not use with anyone else; scanning
behaves the opposite way, with many addresses, one port, and few packets each.
So we divide the packets an endpoint received by the packets sent to the same
port across all addresses:
\[
  \mathrm{score}(i{:}p) \;=\;
  \frac{\mathrm{packets}(i{:}p)}{\sum_{j} \mathrm{packets}(j{:}p)} .
\]
A port used with one address gives a score near one, and a port sprayed across a
scan range gives a small one. We return the five highest-scoring endpoints for
verification.

\subsection{Module C: Signature Generation}
\label{app:module-c-method}

We apply the signature generation procedure (\S\ref{method:mod-C}) to each family and role pair. We compare the recorded C2 responses against the benign responses for the same role. These benign responses are critical for our signature generation: a payload or a subset of it only becomes a C2 signature if benign servers do not also send it. 

We extract signature candidates in two ways. For plain-text responses, we tokenize on whitespace and punctuation, replacing dynamic fields like timestamps or counters with Python-based regular expressions. For binary or partially encrypted responses, we extract the longest substrings that recur across multiple C2 responses of the same family. We then subtract the benign set, discarding any candidate that appears in the benign data.

Finally, we refine the survivors. A short string might survive benign subtraction but still be too weak on its own. We harden it by attaching \textit{contextual constraints}, such as the response's position in the exchange, the preceding packets, and inter-arrival timing. A signature only fires when both the payload and its context match. Before a signature enters Signature-DB, we check it against the entire benign Profile-DB and require zero matches. We store each verified signature as a tuple of the family, role, trigger, and match rule.

\subsection{Module D: Measuring Cost}
\label{app:module-d-method}

To calculate the cost term for Eq.~1 in \S\ref{method:mod-D}, we measure on a 
single Google Cloud VM with 16 CPU cores and 32\,GB of RAM running Ubuntu 22.04 
LTS. We run one technique against one target at a time, so no two measurements 
share the machine. For each probe, we count the packets sent at the socket 
layer (\(I\)), the CPU time and peak resident memory of the probing process 
alone (\(O\)), and the number of open ports discovered (\(|P(x_i)|\)). We 
repeat these measurements on several targets and take the mean, since a single 
target can respond unusually slowly.

To ensure a fair comparison, we enforce two constraints. First, we exclude port 
discovery from the cost. Every approach has to discover open ports, so 
including it would shift all methods equally and hide the actual cost 
difference. Second, for binary activation, we measure the entire path a probe 
requires: starting the sandbox, waiting for the binary to contact the target, 
and tearing the sandbox down. This captures the true cost of activation, which 
is paid once per IP:port target probed. In contrast, our techniques pay the 
sandbox cost only once per family, since we profile the server and generate 
signatures ahead of time.

Finally, deployment relies on early stopping. We stop probing a target as soon 
as one technique matches, with the cost-effectiveness ranking deciding the 
order. However, the costs reported in Table~\ref{tab:method-effectiveness-res} 
are measured per technique without early stopping. We do this deliberately, so 
that the ranking is based purely on each technique's independent cost and is 
not biased by the order it produces.

\section{\Module \moduleA: Source code analysis: Detailed Results}
\label{sec:res_sc_analysis_appendix}

We provide a more extensive analysis of the results from \Module \moduleA. \jami{Refer back to the main section ?}

Our semi-automated analysis of 235 unique source codebases reveals three variants of Mirai and four variants of Gafgyt.
\miii{We may need to explain how we define variant: in terms of what communication packets which is our focus or in general?}
This finding suggests that, despite modifications, most codebases in our collection maintain a common workflow, highlighting extensive code sharing and reuse in the development of these variants.

\miii{SPACE: We can shrink: We can say the conclusion our module enalbes to identify the 5 roles (R1,... R5) vs Family Type and show in the table: number of variants (or codebases to have a larger number!) that exhibit that role
and push everything else to appendix.   -- NOT TOP PRIORITY YET!
}

\newlength{\colRole}\setlength{\colRole}{15mm}
\newlength{\colMimpl}\setlength{\colMimpl}{24mm}
\newlength{\colMcov}\setlength{\colMcov}{7mm}
\newlength{\colGimpl}\setlength{\colGimpl}{24mm}
\newlength{\colGcov}\setlength{\colGcov}{7mm}

\begin{table}[ht]
\caption{Role coverage in Mirai and Gafgyt server source.
\emph{Coverage} is the percentage of codebases in that family implementing the role.}
\label{table:sc-analysis}
\centering
\setlength{\tabcolsep}{3pt}
\renewcommand{\arraystretch}{1.2}
\resizebox{\linewidth}{!}{%
\begin{tabular}{|p{\colRole}|p{\colMimpl}|>{\centering\arraybackslash}p{\colMcov}||p{\colGimpl}|>{\centering\arraybackslash}p{\colGcov}|}
\hline
\rowcolor[RGB]{90,240,110}
 & \multicolumn{2}{c||}{\textbf{Mirai (122)}} & \multicolumn{2}{c|}{\textbf{Gafgyt (113)}} \\
\hline
\rowcolor[RGB]{182,232,205}
\textbf{Role} & \textbf{Implementation} & \textbf{Cov.} & \textbf{Implementation} & \textbf{Cov.} \\
\hline
\hline
\cellcolor[RGB]{253,219,76} Role 1: Admin login
  & alt-buffer + telnet (\texttt{admin.go}) & 95\% & --- & --- \\
\hline
\cellcolor[RGB]{253,219,76} Role 2: File hosting
  & loader/hosted files in archive & 95\% & loader/hosted files & 8\% \\
\hline
\cellcolor[RGB]{253,219,76} Role 3: Proliferation
  & not in server source & --- & not in server source & --- \\
\hline
\cellcolor[RGB]{253,219,76} Role 4: IP dedup.
  & silent-connection timeout (180\,s) & 93\% & \texttt{BOTKILL}, \texttt{LOLNOGTFO} & 84\% \\
\hline
\cellcolor[RGB]{253,219,76} Role 5: Bot-to-C2
  & 2-level reg., 3 beacons, 2 attack templates & 94\% & 9 bot-reporting, 3 beacons, 1 attack template & 89\% \\
\hline
\end{tabular}%
}
\end{table}

We confirm that a C2 server performs various \roles.
Table~\ref{table:sc-analysis} illustrates those \roles, their brief description, and the \miok{percentage of binaries of that family} in the SC-DB dataset . 
\miii{Mimon: check if the above is correct}

For the Mirai variants, the server verifies the bot's joining request as bot-registration in 94\% cases, over multiple stateful payload exchanges, highlighting the statefulness \jami{what does this mean? Seeing first time here also I am not sure if this part is relevant given we are talking about source code but we are describing bots joining request ... is it part of source code or activation ?} of active probing. We also find that 93\% of the cases, the servers are involved in beaconing that is initiated by bots to keep the communication alive, and 97\% of the servers follow a specific template for attack commands. In contrast, 95\% of Gafgyt variants accept the bot after a successful TCP handshake without any meaningful bot registration. Although the bot reports the system information of the compromised device to its server in 89\% of cases, these payloads do not impact the server responses. For Gafgyt, we observe that 96\% of the servers initiate the beaconing and 93\% of them issue template-driven attack commands.
\jami{Ignore if not relevant: I am not sure how you get the percentages, as I believe that when we analyze the source code, we check the conditional flow or overall flow. So does it mean 95\% of the codebases for the family use a certain conditional flow that causes TCP handshakes to be accepted for gafgyt ?} 
Additionally, we find that Mirai servers initiate the communication to their admin, sending terminal-specific commands and fixed Telnet negotiation sequences in 95\% of cases. Surprisingly, in 82\% of these cases, the interaction appears on the same port used for C2 communication and is triggered when bot registration fails. By comparison, Gafgyt servers present administrative banners in simple color-coded form with ANSI escape characters on a dedicated port with no distinctive leads for detection. 


Finally, source-code inspection shows that 95\% of Mirai samples include loader-related code and verify admin-login credentials against a server-side SQL database. However, for Gafgyt, the code base mostly contains two files, the server and clients, without a complete botnet package. We observe that only 8\% of the Gafgyt codebase comes with a loader code segment. The admin credentials of Gafgyt are seen to be stored in simple text files.


\section{Extended Ethical Considerations.}
\label{app:ethics}
We restrict target selection to subnets already reported as hosting malicious
activity, and family-specific port priorities keep the volume we send low. We
check liveness first and skip unreachable hosts or hosts presenting a well-known
benign banner, and we stop probing a target as soon as we identify it as
malicious.

We collect no personal or end-user data; our analysis is limited to server-side
behavior and network-level metadata. We retain profiles and logs for the
duration of the study and delete raw packet captures after analysis. We validate
detected C2 servers against public threat intelligence and share the indicators
we collect with the security community on request. All detections are intended
for defensive use.